\documentclass[10pt,
 prd,
 twocolumn,
 superscriptaddress,
 numerical,
 showpacs,
 amsmath,amssymb,
 aps,
 nofootinbib,
longbibliography,
 floatfix
]{revtex4-1}

\usepackage{bm}
\usepackage{bbm}
\usepackage{bbold}
\usepackage{cancel}
\usepackage{slashed}
\usepackage{upgreek}
\usepackage{verbatim}
\usepackage{graphicx}
\usepackage{combelow} 
\usepackage{MnSymbol}
\usepackage{mathtools}
\usepackage[usenames,dvipsnames,svgnames,table]{xcolor}
\usepackage[colorlinks=True,linkcolor=blue,citecolor=blue,urlcolor=blue]{hyperref}

\definecolor{MAGENTA}{rgb}{0.925,0.0,0.549}
\definecolor{purple}{rgb}{0.8,0,0.6}
\definecolor{forest}{RGB}{50,150,50}

\allowdisplaybreaks

\begin{document}

\title{Time crystal based on negative moment of inertia}

\author{Maxim Chernodub}
\affiliation{Institut Denis Poisson, CNRS UMR 7013, Universit\'e de Tours, Universit\'e d'Orl\'eans, 
Parc de Grandmont, Tours, 37200, France}
\affiliation{Department of Physics, West University of Timi\cb{s}oara, Bd.~Vasile P\^arvan 4, Timi\cb{s}oara 300223, Romania}

\author{Frank Wilczek}
\affiliation{Center for Theoretical Physics, Massachusetts Institute of Technology, Cambridge, Massachusetts 02139, USA}
\affiliation{T. D. Lee Institute, Shanghai 201210, China}
\affiliation{Wilczek Quantum Center, Department of Physics and Astronomy, Shanghai Jiao Tong University, Shanghai 200240, China }
\affiliation{Department of Physics and Origins Project, Arizona State University, Tempe, Arizona 25287, USA}
\affiliation{Department of Physics, Stockholm University, AlbaNova University Center, 106 91 Stockholm, Sweden}
\affiliation{Nordita, Stockholm University and KTH Royal Institute of Technology, Hannes Alfv\'{e}ns v\"{a}g 12, SE-106 91 Stockholm, Sweden}

\begin{abstract}
We discuss an idealized model in which the fluctuations of quantum fields produce a negative moment of inertia. We show that the thermodynamic ground state of this system corresponds to a spontaneously rotating time-crystalline phase that breaks continuous time-translation symmetry without external driving. Some no-go theorems and their evasion in this model are discussed briefly.  A key enabling mechanism is that in quantum theory the energy density need not be positive locally.  
\end{abstract}

\date{\today}

\maketitle

\section{Introduction}

Time crystals~\cite{Wilczek2012, Shapere2012} extend the concept of spontaneous symmetry breaking, one of the central ideas of modern theoretical physics, to time-translation symmetry. They share a certain analogy with ordinary crystals, where the continuous translational symmetry of space is reduced to a subgroup of discrete translations. Similarly, the ground state of a time crystal breaks the translational symmetry of time. The simplest intuitively clear illustration of this exotic phase is a physical body that exhibits permanent rigid rotation with a constant angular velocity in its thermodynamic ground state.

Soon after the idea of time crystals was put forward~\cite{Wilczek2012, Shapere2012}, it was argued that the time-crystalline order is incompatible with the very concept of thermal equilibrium in broad classes of isolated systems with short-range interactions~\cite{Bruno2013, Nozires2013, Watanabe2015}. In view of these no-go theorems, the experimental search for time-crystalline phases turned to externally driven many-body environments that sustain out-of-equilibrium states stabilized by interactions (for a review, see Refs.~\cite{Else2020, Sacha2020, Zaletel2023}).

Subsequent experiments observed time-crystalline states in periodically driven systems, where the relevant symmetry is not a continuous time translation but a discrete time-translation symmetry imposed by an external driving background~\cite{Else2016, Yao2017, Zhang2017, Choi2017}. A spontaneous breaking of this discrete time-shift symmetry manifests itself as a robust subharmonic response protected against weak perturbations. A continuous counterpart of the time crystals~\cite{Bua2019, Keler2019} was later reported in driven systems that do not enforce a specific oscillation period~\cite{Kongkhambut2022}. Boundary time crystals exhibit spontaneous breaking of continuous time-translation symmetry in a macroscopic subsystem coupled to a larger environment~\cite{Iemini2018, Carollo2022}.

Nonetheless, one may still ask whether the no-go theorems~\cite{Bruno2013, Nozires2013, Watanabe2015}, which rule out time crystals in thermal equilibrium of closed systems, are universally applicable. Recently, the validity of the no-go theorems has been challenged in Ref.~\cite{Niemi2025} following the proposed realizations of Hamiltonian time crystals in the truncated models of closed polymer lattice chains~\cite{Dai2019, Alekseev2020} and constrained vortex dynamics in Bose-Einstein condensates~\cite{Garaud2021}. 

In this paper, we present an explicit theoretical realization of equilibrium time-crystalline order in a semiclassical ring system in the absence of external driving. At small angular velocities, the kinetic rotational term has a negative sign owing to a negative static moment of inertia that arises from zero-point quantum fluctuations in the ring. When the system is allowed to exchange angular momentum with its environment, the non-rotating state becomes unstable toward spontaneous rotation. At a certain angular velocity, a runaway growth gets balanced by rapidly rising classical kinetic energy, thus bringing the system to a permanently rotating and stable ground state, a time crystal. 

In classical mechanics, a negative moment of inertia may appear as an effective, typically frequency-dependent, dynamical response that emerges in an externally driven or an actively controlled system with internal resonances~\cite{Favier2018, Hung2025, Loncar2022}. In rotational metamaterials, this parameter is naturally expressed as an effective density of moment of inertia, which may become negative in a finite spectral window~\cite{Favier2018, Hung2025}. Consequently, the rotational energy contains a negative kinetic term, leading to an instability of the static state towards a stable oscillatory or rotational motion~\cite{Loncar2022, Liu2023, Yang2021}. 

In contrast, we discuss an idealized model that is neither externally driven nor supported by an external energy supply. As we argue below, our semiclassical model provides a thermodynamic realization of the classical time-crystal construction~\cite{Shapere2012} and, at the same time, gives an example of a model that confronts the existing no-go theorems~\cite{Bruno2013, Nozires2013, Watanabe2015}. 

The structure of the paper is as follows. In Section~\ref{sec_basics_negative_I}, we present the basics of the thermodynamics of rotation. In Section~\ref{sec_negative_I}, we introduce a toy model characterized by a negative static moment of inertia and demonstrate that it supports time-crystalline ground states. Then in Section~\ref{sec_no_go}, we briefly highlight a derivation of a simple and widely used no-go theorem that forbids the very existence of a negative moment of inertia in a thermal equilibrium of a generic thermodynamic system. 

In Section~\ref{sec_example_TC}, we propose a model of a quantum massless scalar field on a classical ring that possesses a negative static moment of inertia generated by zero-point fluctuations. The key observation is that the renormalized local energy density in quantum field theory can take negative values. The non-rotating state appears to be thermodynamically unstable, favoring a spontaneously rotating time-crystalline state. We discuss the stability of the time-crystalline state and briefly speculate on the feasibility of realizing this idea in an experiment. 

In Section~\ref{sec_spontaneous_T-breaking}, we discuss spontaneous breaking of time-translation symmetry, no-go theorems, the thermodynamic limit and the long-range time-crystalline order within the scope of our semiclassical ring-field model. 

Our conclusions are given in the last section. Appendix~\ref{app_energy_momentum_tensor} includes supplemental material on the Hamiltonian formulation of the problem, the Wightman function, two- and four-point correlation functions of the massless scalar field on the ring, and the corresponding energy-momentum tensor in the corotating and laboratory reference frames.

\section{Thermodynamics of rotation} 
\label{sec_basics_negative_I}

\subsection{Basic thermodynamic relations}

Consider a physical body in global thermal equilibrium that undergoes uniform, time-independent rotation about one of its principal axes of inertia with an angular velocity~$\boldsymbol{\Omega}$. Assume that the body carries an angular momentum $\boldsymbol{J}$. Depending on which quantity is controlled externally, $\boldsymbol{\Omega}$ or $\boldsymbol{J}$, the system can be described, respectively, either by the free energy in the (non-inertial) reference frame that co-rotates with the body, $F_{\rm rot} = F_{\rm rot}({\boldsymbol{\Omega}})$, or by the free energy $F_{\rm lab} = F_{\rm lab}(\boldsymbol{J})$ associated with the (inertial) laboratory reference frame.

The free energies in the laboratory and corotating reference frames are related by a Legendre transform:
\begin{align}
    F_{\rm lab} = F_{\rm rot} + {\boldsymbol{\Omega}} \cdot {\boldsymbol{J}}\,,
    \label{eq_Legendre}
\end{align}
where, in thermal equilibrium~\cite{LL5},
\begin{align}
{\boldsymbol J} = - {\biggl(\frac{\partial F_{\rm rot}({\boldsymbol{\Omega}})}{\partial \boldsymbol \Omega} \biggr)}_{T,\dots}\!, 
\qquad
\label{eq_J_def}
{\boldsymbol \Omega} = {\biggl(\frac{\partial F_{\rm lab} ({\boldsymbol{J}})}{\partial \boldsymbol J} \biggr)}_{T,\dots}\!.
\end{align}
The angular momentum $\boldsymbol{J}$ and the angular velocity $\boldsymbol{\Omega}$ enter the free energies as conjugate variables.

If a body rotates about one of its principal axes of inertia, its angular momentum and angular velocity are co-aligned with each other, ${\boldsymbol J} \| {\boldsymbol \Omega}$. In the linear-response regime, ${\boldsymbol J} = I {\boldsymbol \Omega}$. The proportionality coefficient is the thermodynamic moment of inertia $I$, which characterizes the mechanical resistance of the body with respect to isothermal changes in its rotational motion. In a general case of a non-linear response, the moment of inertia is defined as a thermodynamic susceptibility of the system with respect to rotation:\footnote{Although the mechanical moment of inertia of a three-dimensional body is a tensor, we consider only rotations about a principal axis, where the rotational response reduces to a single component with the corresponding principal moment of inertia~$I$.}
\begin{align}
	I(\Omega) = - {\left( \frac{\partial^2 F_{\rm rot}}{\partial \Omega^2} \right)}_{T}\,.
	\label{eq_I_def}
\end{align}
where $\Omega$ is the rotational frequency. We focus only on rotation about one of its principal axes of inertia that we align it with the $z$ axis, setting ${\boldsymbol{\Omega}} = \Omega \, {\bf e}_z$ and ${\boldsymbol{J}} = J \, {\bf e}_z$. We assume that the system can exchange energy and angular momentum with an external environment.

The thermodynamic ground state of the system at a fixed angular velocity $\boldsymbol{\Omega}$ corresponds to a minimum of the corotating free energy $F_{\rm rot} = F_{\rm rot}({\boldsymbol{\Omega}})$ with respect to its internal degrees of freedom that label the internal thermodynamic microstates. On the contrary, the global thermodynamic ground state of the system, viewed as a physical body with rotational motion as its only dynamical degree of freedom, is determined by the global minimum of the laboratory-frame free energy, $F_{\rm lab} = F_{\rm lab}(\boldsymbol{J})$, with respect to the angular momentum $\boldsymbol{J}$.

\subsection{Rotation of conventional physical bodies} 

One can argue that the second thermodynamic relation in Eq.~\eqref{eq_J_def} automatically implies that any closed system in its rotational ground state, given by the minimum of the free energy $F$, should not rotate, thus firmly ruling out the very existence of time crystals. However, it is also reasonable to question whether this conclusion can reliably be extended to all mechanical systems because the mentioned argument relies on the implicit assumption that the laboratory-frame free energy $F_{\rm lab} = F_{\rm lab}(\boldsymbol{J})$ is analytic as a function of the angular momentum $\boldsymbol{J}$. The latter assertion, in turn, is based on the conventional premise that the moment of inertia is positive, $I > 0$. 

Indeed, the free energy of a slowly rotating ordinary system in the corotating reference frame is 
\begin{align}
	F_{\rm rot} ({\boldsymbol{\Omega}}) = - \frac{1}{2} I {\boldsymbol{\Omega}}^2\,, 
    \label{eq_F_rot_Omega}
\end{align}
where the moment of inertia $I > 0$ is assumed to be independent of the angular velocity. The laboratory-frame free energy, obtained via the Legendre transform~\eqref{eq_Legendre}, takes a familiar form: 
\begin{align}
	F_{\rm lab}({\boldsymbol{J}}) = \frac{1}{2 I} {\boldsymbol{J}}^2\,, 
    \label{eq_F_J}
\end{align}
which has a global minimum at ${\boldsymbol{J}} = 0$. Then, the second thermodynamic relation in Eq.~\eqref{eq_J_def} gives ${\boldsymbol{\Omega}} = 0$ implying that the body does not rotate in its thermodynamic ground state in perfect agreement with our intuition.

\section{Negative moment of inertia}
\label{sec_negative_I}

\subsection{Free energy} 
\label{sec_free_energy}

Consider now a hypothetical system that possesses a negative moment of inertia at vanishing angular velocity, $I = I(\Omega = 0) < 0$. The moment of inertia is a thermodynamic susceptibility~\eqref{eq_I_def} that, similarly to the specific heat, cannot be negative in the thermodynamic equilibrium. Hence, a static $\Omega = 0$ state is thermodynamically unstable. This conclusion is already evident in the simplest setting, where the corotating-frame free energy~\eqref{eq_F_rot_Omega} has a quadratic dependence on $\Omega$. When $I<0$, the associated laboratory-frame free energy~\eqref{eq_F_J} is unbounded from below, implying a spontaneous runaway of the system toward states with increasingly large angular momentum~$J$.

In order to stabilize the thermodynamic state in a system with a negative moment of inertia, we introduce a quartic $\Omega^4$ contribution into the free energy:
\begin{align}
	F_{\rm rot}^{\mathrm{(tc)}} =  - \frac{\kappa_2^2}{4 \kappa_4} - \frac{\kappa_2}{2} \Omega^2 - \frac{\kappa_4}{4} \Omega^4\,,
	\label{eq_F_tc}
\end{align}
where $\kappa_2 = - |\kappa_2| < 0$ and $\kappa_4 >0$ are phenomenological parameters.\footnote{A relevant thermodynamic example of a $\kappa_4 >0$ system is given by a relativistic gas of free massless bosons~\cite{Ambrus:2023bid}.} The subscript ``tc'' in Eq.~\eqref{eq_F_tc} refers to the {\bf t}ime-{\bf c}rystalline nature of this simple system, which will be clarified below.

The moment of inertia~\eqref{eq_I_def} of the system~\eqref{eq_F_tc} is
\begin{align}
    I(\Omega) = \kappa_2 + 3 \kappa_4 \Omega^2\,.
    \label{eq_I_Omega}
\end{align}
The quadratic coefficient $\kappa_2 < 0$ corresponds to the static moment of inertia defined at a vanishing angular velocity, $\Omega = 0$. A positive quartic coefficient, $\kappa_4 > 0$, can arise from centrifugal redistribution in a deformable body.\footnote{An intuitive classical analogue is provided by water in a rotating container. The centrifugal redistribution of the fluid density toward the boundary leads to an increase in the total moment of inertia, implying $\kappa_4 > 0$.}.

In the following, we use the dimensionless variables,
\begin{align}
    \omega = &\, \frac{\Omega}{\Omega_0}\,, 
    \qquad
    j = \frac{J}{J_0}\,,
    \qquad
    {\mathsf i} = \frac{I}{I_0}\,, \nonumber \\
    f_{\rm rot}^{\rm{(tc)}} = &\, \frac{F_{\rm rot}^{\rm{(tc)}}}{F_0}\,,
    \qquad\quad
    f_{\rm lab}^{\rm{(tc)}} = \frac{F_{\rm lab}^{\rm{(tc)}}}{F_0}\,,
    \label{eq_normalized_quantities}
\end{align}
defined in terms of the natural scales for the angular velocity $\Omega_0$, the angular momentum $J_0$, the moment of inertia $I_0$, and the free energy $F_0$, respectively:
\begin{align}
    \Omega_0 {=} \sqrt{\frac{|\kappa_2|}{\kappa_4}}, 
    \quad\ 
    J_0 {=} \kappa_4 \Omega_0^3,
    \quad\ 
    I_0 {=} |\kappa_2|,
    \quad\
    F_0 {=} \frac{\kappa_2^2}{4 \kappa_4}.
\label{eq_normalization}
\end{align}

Then, the free energy in the corotating frame~\eqref{eq_F_tc},
\begin{align}
    f_{\rm rot}^{\mathrm{(tc)}} = - (\omega^2 - 1)^2\,.
    \label{eq_f_tilde}
\end{align}
The free energy in the laboratory reference frame can be found with the help of the Legendre transform~\eqref{eq_Legendre}:
\begin{align}
    f_{\rm lab}^{\mathrm{(tc)}}(j) = 3 \omega^4(j) - 2 \omega^2(j) - 1\,,
    \label{eq_f_j}
\end{align}
where the angular frequency $\omega = \omega(j)$ is provided by an appropriate solution of Eq.~\eqref{eq_J_def}:
\begin{align}
    j = \omega (\omega^2 - 1)\,.
    \label{eq_j_omega}
\end{align}

The thermodynamic relation~\eqref{eq_j_omega} between the angular frequency $\omega$ and the angular momentum $j$ has, in general, multiple roots $\omega = \omega_n(j)$, with $n=1,2,3$. The ground-state solution corresponds to the global minimum of the free energy in the laboratory frame~\eqref{eq_f_j}, which selects a suitable root of Eq.~\eqref{eq_j_omega}. As the angular momentum $j$ crosses certain values, the minimization requirement alters the roots of Eq.~\eqref{eq_j_omega}, forcing the laboratory-frame free energy~\eqref{eq_f_j} to exhibit a non-analytic, discontinuous behavior. This observation renders the previously mentioned argument, which relies on an implicit assumption of analyticity of the free energy, inapplicable to systems with a negative moment of inertia.

The logic behind our example, summarized in Eqs.~\eqref{eq_f_tilde}, \eqref{eq_j_omega} and \eqref{eq_f_j}, builds explicitly on the idea of the classical time crystals~\cite{Shapere2012} applied to the thermodynamics of rotation. Within this analogy, the free energy in the corotating reference frame $F_{\rm rot}^{\rm(tc)}(\Omega)$ corresponds to a (minus) Lagrangian $F_{\rm rot}^{\rm(tc)}(\Omega) \sim - {\cal L}(\dot{x})$ of a mechanical system characterized by the coordinate $x$ and the linear velocity~$\dot x$. The mechanical Lagrangian has only kinetic terms expressed in powers of the velocity~$\dot x$, which is naturally associated with the angular velocity $\Omega \sim \dot{x}$ of our thermodynamic example. 

The Legendre transformation~\eqref{eq_Legendre} brings the thermodynamic description to the laboratory reference frame, where the free energy $F_{\rm lab}^{\rm(tc)}(J)$ plays the role of a Hamiltonian $F^{\rm(tc)}_{\rm lab}(J) \sim H(p)$. The linear momentum $p$ is thus a natural counterpart of the angular momentum, $J \sim p$. Furthermore, the multivaluedness of the laboratory free energy~\eqref{eq_f_j} as a function of the angular momentum~\eqref{eq_j_omega} corresponds to the multivaluedness of the Hamiltonian $H(p)$ as a function of momentum. The latter property is the hallmark of the classical time crystals~\cite{Shapere2012}, which admits a branched Hamiltonian quantization developed in Ref.~\cite{Shapere2012Branched}. In our example~\eqref{eq_F_tc}, the classical time-crystalline behavior is promoted by the negative moment of inertia, $I < 0$, that makes the quadratic and quartic terms in the free energy opposite in sign.

\begin{figure}[!htb]
\centering
  \includegraphics[width=0.995\linewidth]{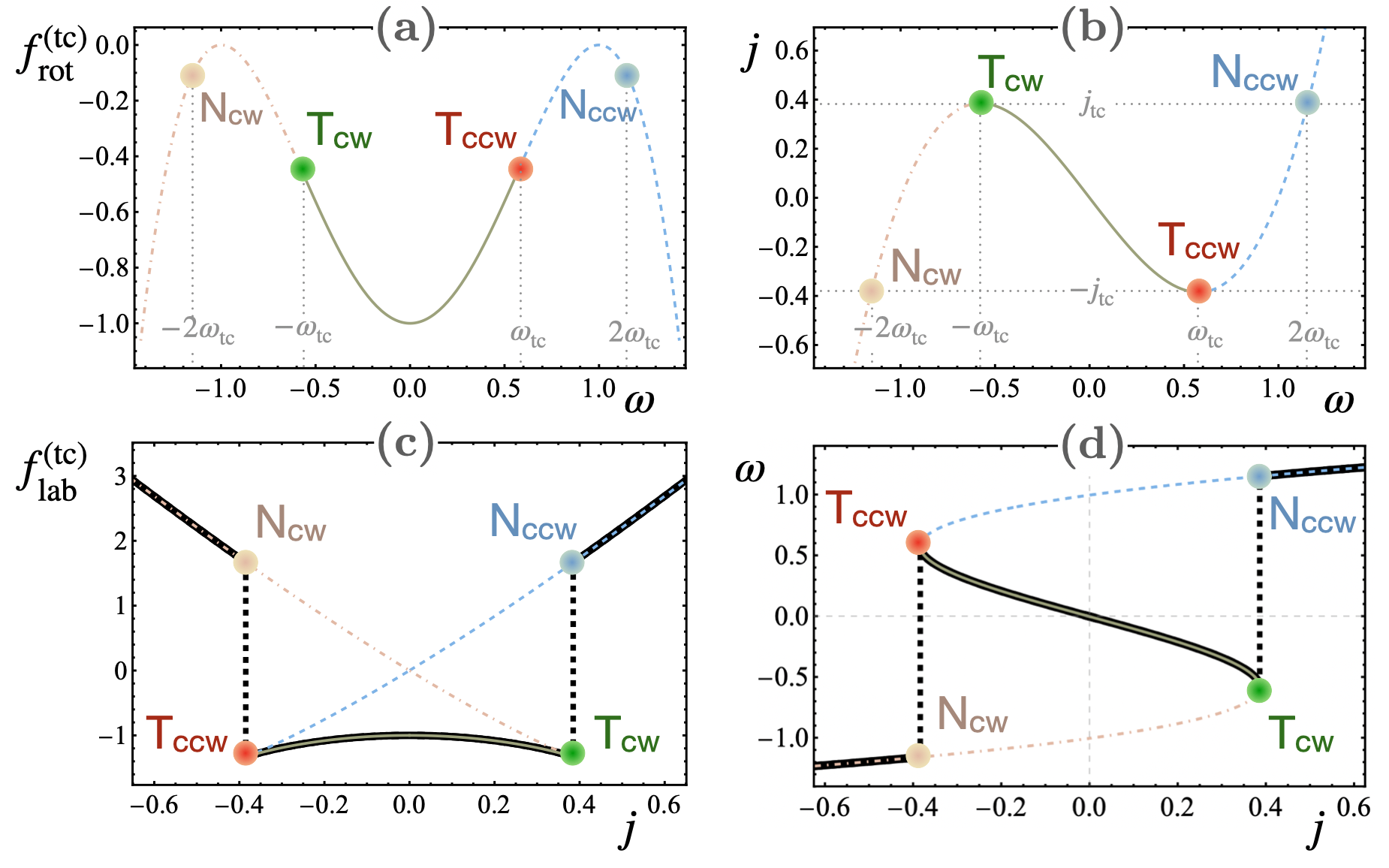}
  \caption{Thermodynamics of a rotating system with a negative moment of inertia: {\bf (a)} the free energy in the corotating reference frame~\eqref{eq_f_tilde} and {\bf (b)} the angular momentum~\eqref{eq_j_omega} as functions of the angular frequency $\omega$; {\bf (c)} the free energy in the laboratory frame~\eqref{eq_f_j} and {\bf (d)} the angular frequency as functions of the angular momentum $j$. The thick black lines mark the thermodynamic ground state. The pink, blue, and green lines correspond to the normal clockwise and normal counterclockwise rotations and rotating states with negative moments of inertia, respectively. The positions of the clockwise, ${\rm T}_{\rm cw}$, and the counterclockwise, ${\rm T}_{\rm ccw}$, time-crystalline ground states and their normal-state counterparts, ${\rm N}_{\rm ccw}$ and $ {\rm N}_{cw}$, respectively, are given in Table~\ref{tbl_points}.}
  \label{fig_negative_thermodynamics}
\end{figure}

\begin{table}[!thb]
\begin{tabular}{c|c|c|c|c|}
  & ${\mathrm T}_{\rm ccw}$ & ${\mathrm T}_{\rm cw}$ & ${\mathrm N}_{\rm ccw}$ & ${\mathrm N}_{\rm cw}$ \\
\hline
$\omega/\omega_{\rm tc}$  &  $\phantom{-}1$ & $-1$ & $2$ & $-2$ \\
$j/j_{\rm tc}$            & $-1$ &  $\phantom{-}1$ & $1$ & $-1$ \\
${\sf i}$            & $0$ &  $0$ & $3$ & $\phantom{-}3$ 
\end{tabular}
\caption{The angular frequency, the angular momentum, and the moment of inertia in the normalized units~\eqref{eq_normalized_quantities} in the time-crystalline (${\rm T}_{\rm cw/ccw}$) and normal (${\rm N}_{\rm cw/ccw}$) states~\eqref{eq_omega_j_tc}.}
\label{tbl_points}
\end{table}

\subsection{Thermodynamics and phase structure} 

Thermodynamics of the time-crystalline rotational system~\eqref{eq_F_tc} is illustrated in Fig.~\ref{fig_negative_thermodynamics}. Figure~\ref{fig_negative_thermodynamics}(a) shows the normalized free energy $f_{\rm rot}^{\rm (tc)}$ in the corotating reference frame~\eqref{eq_f_tilde} which has an inverted double-well profile.

Figure~\ref{fig_negative_thermodynamics}(b) shows the angular momentum~\eqref{eq_J_def} as a function of the angular frequency $\omega$. The angular momentum has two extrema ${\rm T}_{\rm cw}$ and ${\rm T}_{\rm ccw}$ that are degenerate in momentum $j$ with their normal counterparts, ${\rm N}_{\rm ccw}$ and ${\rm N}_{\rm cw}$, respectively. These four points (${\rm T}_{\rm cw/ccw}$ and ${\rm N}_{\rm cw/ccw}$) are listed in Table~\ref{tbl_points} in units of the normalized angular frequency~$\omega_{\mathrm{tc}}$ and the angular momentum~$j_{\mathrm{tc}}$: 
\begin{align}
    \omega_{\mathrm{tc}} = \frac{1}{\sqrt{3}} = 0.577\dots\,,
    \quad\    
    j_{\mathrm{tc}} = \frac{2}{3 \sqrt{3}} = 0.385\dots\,.
    \label{eq_omega_j_tc}
\end{align}

Figure~\ref{fig_negative_thermodynamics}(b) demonstrates the non-monotonic nature of the angular momentum~\eqref{eq_j_omega} as a function of the angular frequency, $j = j(\omega)$. This property gives rise to a remarkable multivaluedness of the laboratory-frame free energy~\eqref{eq_Legendre}. As shown in Fig.~\ref{fig_negative_thermodynamics}(c), the free energy develops several branches in the interval $|j| \leqslant j_{\rm tc}$ of angular momentum. Its resulting structure exhibits a striking resemblance to the multi-valued energy of the classical mechanical time crystal proposed in Ref.~\cite{Shapere2012}.

The ground state, which corresponds to the global minimum of the laboratory free energy $f_{\rm lab}^{\rm (tc)}$, is shown in Fig.~\ref{fig_negative_thermodynamics}(c) by the thick line. Due to the multi-valuedness of $f_{\rm lab}^{\rm (tc)} = f_{\rm lab}^{\rm (tc)}(j)$, the ground state has non-analytic discontinuities at the points ${\rm T}_{\rm cw}$ and ${\rm T}_{\rm ccw}$ at the angular momenta $j = j_{\rm tc}$ and $j = - j_{\rm tc}$, respectively. The time-crystalline points ${\rm T}_{\rm cw}$ and ${\rm T}_{\rm ccw}$ correspond to the extrema of the angular momentum, shown in Fig.~\ref{fig_negative_thermodynamics}(b), and to the inflection points of the corotating free energy, given in Fig.~\ref{fig_negative_thermodynamics}(a). 

The points ${\rm T}_{\rm cw}$ and ${\rm T}_{\rm ccw}$ are the time-crystalline ground states characterized by a non-vanishing angular velocity given by the second thermodynamic relation in Eq.~\eqref{eq_J_def}. At each time-crystalline ground state, the system rotates either in clockwise (${\rm T}_{\rm cw}$) or counterclockwise (${\rm T}_{\rm ccw}$) directions, thus breaking the time-translational symmetry. 

The moment of inertia, defined as the susceptibility~\eqref{eq_I_def}, vanishes in the time-crystalline points, ${\rm T}_{\rm cw}$ and ${\rm T}_{\rm ccw}$, and takes a non-zero value in their normal counterparts, ${\rm N}_{\rm cw}$ and ${\rm N}_{\rm ccw}$, as shown in Table~\ref{tbl_points}.

Finally, Figure~\ref{fig_negative_thermodynamics}(d) illustrates a non-trivial pattern in the rotational response of the ground state of the time-crystalline system. At sufficiently low negative angular momentum, $j < - j_{\rm tc} < 0$, the system spins clockwise as an ordinary body. As we increase its angular momentum to the critical value $j = - j_{\rm tc}$, it reaches the normal point ${\rm N}_{\rm cw}$, above which the system experiences a spontaneous transition to the time-crystalline point, ${\rm N}_{\rm cw} \to {\rm T}_{\rm ccw}$. Thus, as the angular momentum increases infinitesimally across the critical value $j = - j_{\rm tc}$, the system spontaneously alters its rotation from a clockwise to a counterclockwise direction. 

As the angular momentum increases further, the system passes through the symmetric point $j=0$. Here, the rotation changes its direction from counterclockwise to clockwise, maintaining still anti-parallel orientations of the angular velocity $\omega$ and the angular momentum~$j$. However, as the angular momentum reaches the second time-crystalline point ${\rm T}_{\rm cw}$ at $j = + j_{\rm tc}$ and advances beyond it, the system returns to a normal state, ${\rm T}_{\rm cw} \to {\rm N}_{\rm ccw}$, at which the directions of the angular frequency $\omega$ and the angular momentum~$j$ coincide. 

The transitions between the normal and time-crystalline states, ${\rm N}_{\rm cw/ccw} \leftrightarrow {\rm T}_{\rm ccw/cw}$, are characterized by a discontinuity in the free energy $F_{\rm tc}$, as shown in Fig.~\ref{fig_negative_thermodynamics}(c). Consequently, the transition from the normal state, characterized by unbroken time-translation symmetry, to the time-crystalline state, in which this symmetry is spontaneously broken, is a {\it zeroth-order} phase transition~\cite{Maslov2004, Bar2018, Hou2021}. The non-analyticity of the free energy at time-crystalline points has a straightforward interpretation within the Landau paradigm, which states that thermodynamic phases with different symmetries should be separated by a thermodynamic singularity, a phase transition~\cite{LL9}.

\subsection{Moment of inertia and stability} 

The global minimum of the free energy of the system, shown in Fig.~\ref{fig_negative_thermodynamics}(c), is achieved at the states ${\rm T}_{\rm cw/ccw}$, where both the angular momentum and the angular frequency are nonzero. These are time-crystalline ground states, in which the physical body undergoes perpetual rotation.

A non-rotating state of an object with a negative static moment of inertia $I < 0$ exhibits an instability since the free energy in the laboratory frame has a negative curvature at $j=0$ [see Fig.~\ref{fig_negative_thermodynamics}(c)]. The static state experiences a spontaneous transition into one of the time-crystalline states, ${\rm T}_{\rm cw}$ or ${\rm T}_{\rm ccw}$ with $j \neq 0$, that possess a lower free energy than the non-rotating $j=0$ state. The transition proceeds via an exchange of angular momentum of the system with the environment.

\begin{figure}[!htb]
\centering
  \includegraphics[width=0.8\linewidth]{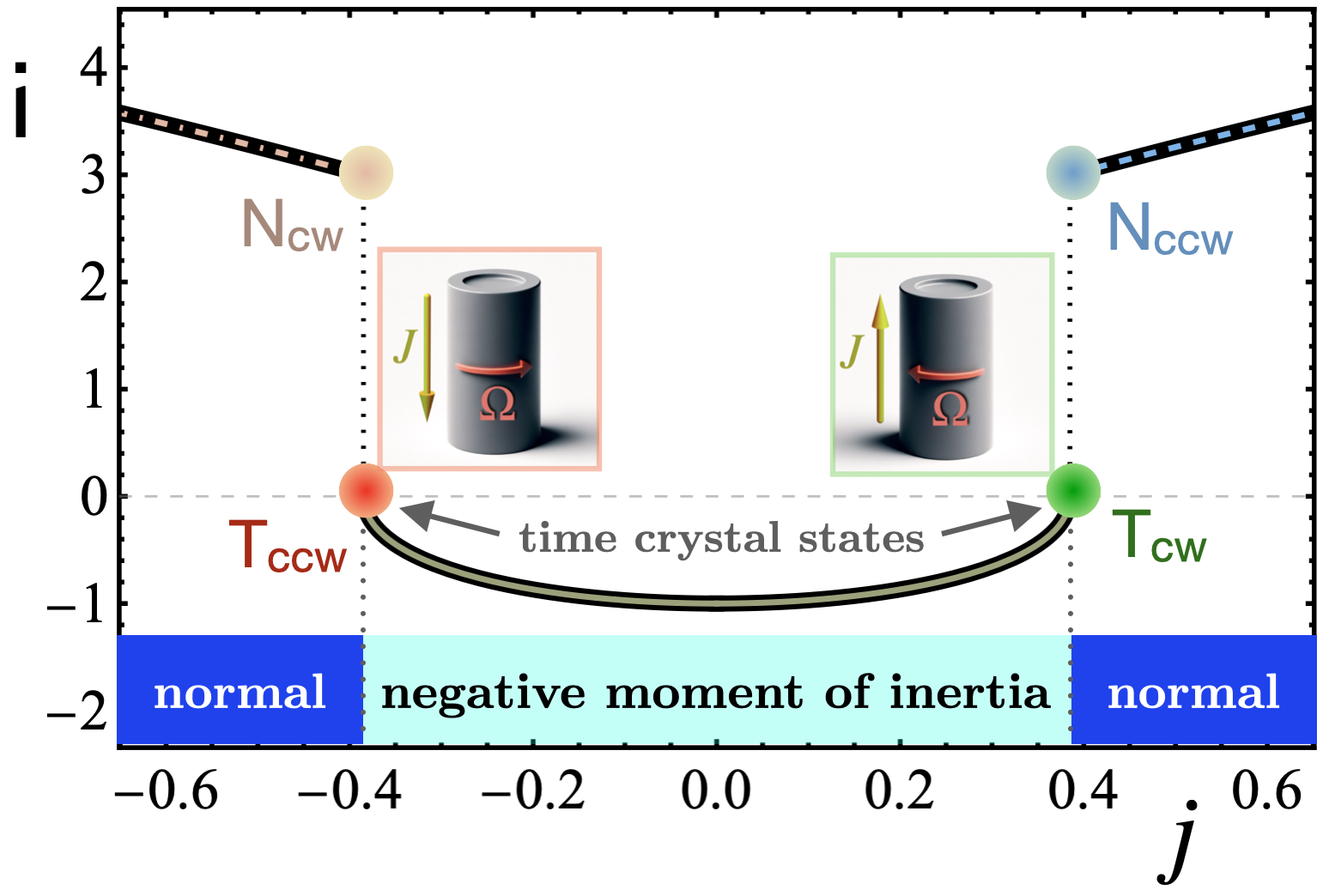}
  \caption{Dimensionless moment of inertia~\eqref{eq_i} in the thermodynamic ground state is shown as the function of the angular momentum $j$. The insets schematically demonstrate the relative orientation of the angular momentum $\boldsymbol{J}$ and the sense of rotation $\boldsymbol{\Omega}$ at the time-crystalline ground states ${T}_{\rm cw/ccw}$. The notations follow Fig.~\ref{fig_negative_thermodynamics} with critical points given in Table~\ref{tbl_points}.}
  \label{fig_negative_phase}
\end{figure}

Figure~\ref{fig_negative_phase} shows the phase diagram of the system along with the normalized moment of inertia~\eqref{eq_I_Omega},
\begin{align}
    {\mathsf i}(j) = 3 \omega^2(j) - 1\,.
    \label{eq_i}
\end{align}
The moment of inertia takes negative values in the range of the angular momenta $|j| < j_{\rm tc}$ located in between the points ${\rm T}_{\rm ccw}$ (negative $j$ and positive $\omega$) and ${\rm T}_{\rm cw}$ (positive $j$ and negative $\omega$). This exotic negative-$I$ phase is surrounded by the usual positive-$I$ phases at $|j| > j_{\rm tc}$ with the clockwise (negative $\omega$ and $j$) and counterclockwise (positive $\omega$ and $j$) phases at higher angular momenta. At the time-crystalline points ${\rm T}_{\rm cw}$ and ${\rm T}_{\rm ccw}$, the moment of inertia vanishes, $I=0$.

\section{A simple no-go argument}
\label{sec_no_go}

In this section, we give a simple and apparently compelling argument implying that the very notion of a negative moment of inertia is inconsistent within conventional thermodynamics. In the next section, we show how this no-go argument can be circumvented.

Consider either a classical or quantum system described by a generic many-body Hamiltonian $H$. We assume that the system is in a global thermal equilibrium, implying that the physical body rigidly rotates uniformly with a time-independent angular velocity $\boldsymbol{\Omega} = \Omega \, {\bf{e}_I}$ about one of its principal axes of inertia $\bf{e}_{I}$. In the corotating reference frame, the Hamiltonian is
\begin{align}
    H_{\rm rot} = H_{\rm lab} - \Omega J\,,
    \label{eq_H_rot_T}
\end{align}
and $\boldsymbol{J} = J\bf{e}_I$ is the angular momentum collinear with the same axis~$\bf{e}_{I}$.

The thermodynamic equilibrium at a fixed temperature $T$ and a fixed angular velocity ${\Omega}$ is described by the statistical sum $Z \equiv e^{- {F_{\rm rot}}/T} = {\mathrm{Tr}} \, e^{- H_{\rm rot}/T}$, where the trace is taken over the phase space. Differentiating the free energy,
\begin{align}
  F_{\rm rot}(T, \Omega) = - T \ln 
  {\mathrm{Tr}}\,\exp\biggl[- \frac{1}{T} \bigl(H_{\rm lab} - \Omega J\bigr) \biggr]\,.
  \label{eq_tF_rotating}
\end{align}
with respect to the angular velocity $\Omega$ recovers Eq.~\eqref{eq_J_def}.

The (isothermal) moment of inertia is a thermodynamic static susceptibility, which is defined as a linear-response coefficient relating the equilibrium angular momentum $J$ to an infinitesimal change of the angular velocity $\Omega$ at a fixed temperature $T$. One gets from Eq.~\eqref{eq_I_def}
\begin{align}
  I(T,\Omega) = &\, 
  \frac{1}{T} \Bigl(\langle J^2\rangle - \langle J\rangle^2 \Bigr)_{T,\boldsymbol{\Omega}} \nonumber\\
  \equiv &\, \frac{1}{T}\,\langle (\Delta J)^2 \rangle_{T,\boldsymbol{\Omega}} \geqslant 0\,,
  \label{eq_nonegative_I}
\end{align}
where $\Delta J = J - \langle J \rangle$ is the thermodynamic fluctuation of the angular momentum $J$. Here, we explicitly take into account the fact that  the angular-momentum operator $J$ commutes with the rotating Hamiltonian, $[H_{\rm rot}, J] = 0$. 

A non-negativity of the thermodynamic moment of inertia~\eqref{eq_nonegative_I} is obvious. At first sight, this elementary observation appears to exclude the possibility of a negative moment of inertia and, with it, the existence of thermodynamic time crystals. In the next section, we show that this reasoning should be modified when extended to quantum field theory.

\section{An example of a time crystal}
\label{sec_example_TC}

As an example, let us consider a ring that supports a massless scalar field~$\phi$. The ring itself is regarded as a classical object, such as a ring-shaped crystal, whereas the scalar field~$\phi$ is treated as a quantum degree of freedom corresponding, for example, to a (bosonic) collective electronic excitation or an acoustic excitation in the ring. The field $\phi$ contributes to the total energy of the system through its zero-point and thermal  fluctuations. We will be interested in the effect of the zero-point (vacuum) fluctuations on the mechanical rotational properties of the ring. Throughout this work, we restrict ourselves to a strict zero-temperature limit, where thermal fluctuations and the associated thermodynamic contributions are absent.

\subsection{A scalar field on a static ring with a cut}

First, let us consider the zero-point (Casimir) energy associated with zero-point fluctuations of a real-valued, massless scalar field $\phi = \phi(t,\theta)$ on a static (non-rotating) one-dimensional ring~\cite{Milton2001}. The model is described by the relativistic Lagrangian:
\begin{align}
	{\mathcal L }^{(0)} \equiv {\mathcal L }_{\rm lab} = \frac{1}{2} (\partial_t \phi)^2 - \frac{c_\phi^2}{2 R^2} (\partial_\theta \phi)^2\,,
    \label{eq_L}
\end{align}
where $R$ is the radius of the ring, $\theta$ is the angular coordinate, and $c_\phi$ is the propagation velocity of the field~$\phi$. 

\begin{figure}[!htb]
    \centering
    \includegraphics[width=0.5\linewidth]{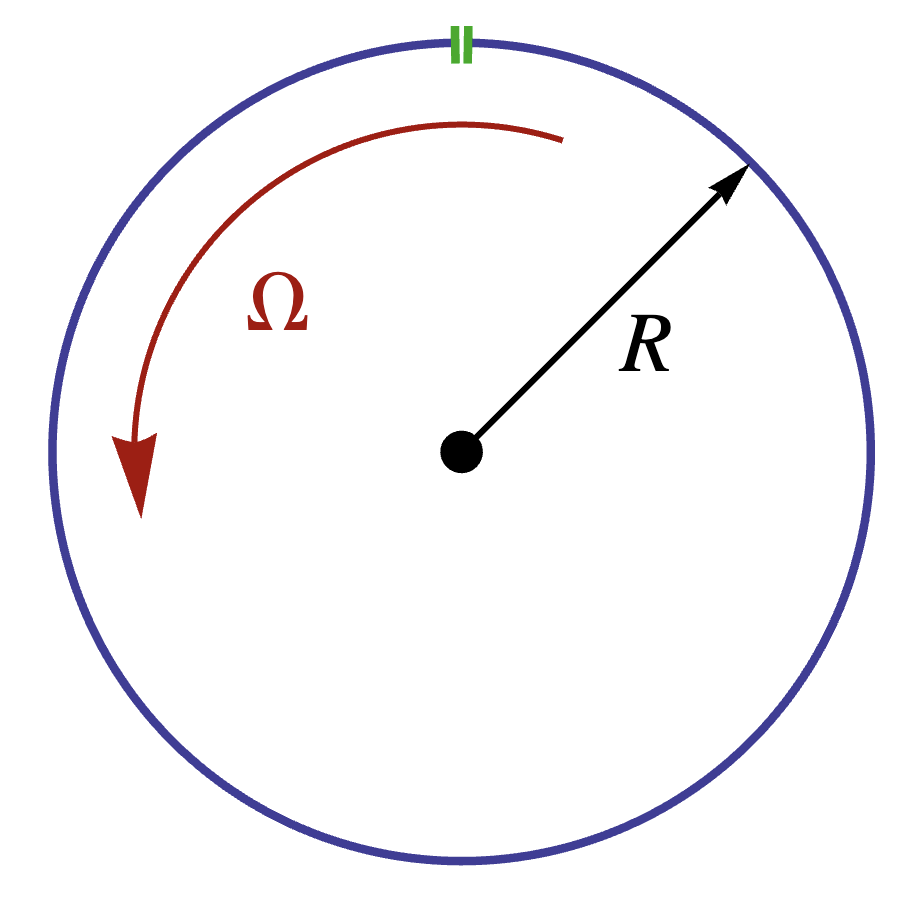}
    \caption{A ring with a Dirichlet cut.}
    \label{fig_ring}
\end{figure}

We assume that the ring has an infinitesimally narrow cut as illustrated in Fig.~\ref{fig_ring}. The cut imposes the Dirichlet boundary condition on the field:
\begin{align}
	\phi(t,\theta = 0) = 0\,.
\end{align}

The eigenmodes of the scalar field satisfy the massless Klein-Gordon equation:
\begin{align}
	\Bigl(\partial_t^2 -\frac{c_\phi^2}{R^2} \partial_\theta^2 \Bigr) \phi(t,\theta) = 0\,.
    \label{eq_KG}
\end{align} 
The solutions, written in a complexified form,
\begin{align}
	u^{(0)}_m(t, \theta)  = \frac{1}{\sqrt{\pi m c_\phi}} e^{- i \omega_m t} \sin \frac{m \theta}{2}\,,
    \label{eq_u0_m}
\end{align}
are standing-wave modes with the eigenfrequencies
\begin{align}
    \omega^{(0)}_m = \frac{c_\phi}{2R} m\,,
    \label{eq_omega0_m}	
\end{align}
labeled by a positive integer $m = 1, 2,\dots$. The modes are orthonormalized,
\begin{align}
	\bigl(u_m^{(0)}, u_n^{(0)}\bigr) = - \bigl(u_m^{(0)*}, u^{(0)*}_n\bigr) = & \, \delta_{mn}\,, 
    \nonumber \\
    \bigl(u^{(0)}_m, u^{(0)*}_n\bigr) = & \, 0\,,
    \label{eq_norm_u0}
\end{align}
with respect to the conserved Hermitian product:
\begin{align}
	 (u,v) = i R \int_0^{2\pi} d \theta\, \bigl[u^* \partial_t v - (\partial_t u)^* v \bigr].
  \label{eq_KG_product}
\end{align}
The superscript ``(0)'' labels the quantities \eqref{eq_L}, \eqref{eq_u0_m} and \eqref{eq_omega0_m}	associated with the nonrotating ring.

Quantum fluctuations contribute to the free energy of the system through the zero-point energy given by a sum over the eigenenergies $\varepsilon^{(0)}_m = \hbar \omega^{(0)}_m$ of all eigenmodes~\eqref{eq_omega0_m}. The physical Casimir energy~\cite{Casimir:1948dh}, is a difference of the vacuum energies on the circle and on an infinite line. One can conveniently compute the Casimir energy via the zeta-function regularization~\cite{Milton2001}: 
\begin{align}
	E^{(0)}_\phi = \frac{1}{2} {\sum_{m=1}^\infty}' \varepsilon^{(0)}_m 
                  = \frac{\hbar c_\phi}{4 R} \zeta(-1) 
                  = - \frac{\hbar c_\phi}{48 R}\,, 
    \label{eq_E_Cas_static}
\end{align}
where the prime in the sum denotes the subtraction of a divergent piece.

\subsection{Zero-point fluctuations in a rotating ring}
\label{sec_zero_point_ring}

The cut breaks the rotational $O(2)$ symmetry of the in-plane rotations of the ring. As a result, the cut makes the scalar field~$\phi$ sensitive to rotation of the ring via the Dirichlet boundary condition.

Let us set the ring into rotation with a constant angular frequency $\Omega$. The angular position of the cut in a rotating ring is $\theta_{\rm cut}(t) = {[\Omega t]}_{\rm 2\pi}$, where $[\dots]_{2\pi}$ stands for ``modulo $2\pi$''. The Dirichlet boundary condition at the cut reads:
\begin{align}
	\phi\bigl(t,\theta = {[\Omega t]}_{2\pi}\bigr) = 0\,.
    \label{eq_cut}
\end{align}

To find the spectrum of the Klein-Gordon equation~\eqref{eq_KG} with the time-dependent Dirichlet boundary condition~\eqref{eq_cut}, it is convenient to work in the corotating reference frame with the time coordinate $t$ and the angular coordinate 
\begin{align}
    \vartheta = {[\theta - \Omega t]}_{2 \pi}\,.
    \label{eq_vartheta}
\end{align}
In the corotating frame, the boundary condition~\eqref{eq_cut} loses its time dependence:
\begin{align}
	\phi(t,\vartheta = 0) = 0\,,
    \label{eq_cut_tilde}
\end{align}
The Lagrangian~\eqref{eq_L} takes the form,
\begin{align}
	{\mathcal L}_{\rm rot} = \frac{1}{2} (D_t \phi)^2 - \frac{c_\phi^2}{2 R^2} (\partial_\vartheta \phi)^2\,,
    \label{eq_L_Omega}
\end{align}
and the Klein-Gordon equation~\eqref{eq_KG} then reads: 
\begin{align}
	\biggl(D_t^2 -\frac{c_\phi^2}{R^2} \partial_\vartheta^2 \biggr) \phi(t,\vartheta) = 0\,,
    \label{eq_KG_tilde}
\end{align}
where
\begin{align}
	D_t = \partial_t - \Omega\partial_\vartheta\,,
\end{align}
is the laboratory (convective) time derivative expressed in the co-rotating coordinates $(t,\vartheta)$.

The eigenmodes of the system~\eqref{eq_cut_tilde} and~\eqref{eq_KG_tilde},
\begin{align}
	u_m(t,\vartheta) = \frac{1}{\sqrt{\pi m c_\phi}} &\,
    \exp\biggl(- i \omega_m t + i \frac{m \Omega R}{2 c_\phi} \vartheta\biggr) \nonumber \\
    &\, \times \sin \frac{m \vartheta}{2}\,,
    \label{eq_standing_wave}
\end{align}
are characterized by the corotating eigenfrequencies:
\begin{align}
	\omega_m(\Omega) = \frac{c_\phi^2 - \Omega^2 R^2}{2 c_\phi R} m \,, 
    \label{eq_tilde_Omega}
\end{align}
where $m = 1,2, \dots$ is a positive integer number. 

The canonical momentum is $\Pi = \partial {\mathcal L}_{\rm rot}/\partial (\partial_t \phi) = D_t \phi$. The conserved Hermitian product for the system~\eqref{eq_L_Omega} is therefore
\begin{align}
 (u,v)_\Omega = i R \int_0^{2\pi}d\vartheta\, \bigl[u^* D_t v - (D_t u)^* v \bigr]\,.
 \label{eq_norm_Omega}
\end{align}
The eigenmodes~\eqref{eq_standing_wave} are orthonormalized with respect to the scalar product~\eqref{eq_norm_Omega} in a manner similar to Eq.~\eqref{eq_norm_u0}:
\begin{align}
	\bigl(u_m, u_n\bigr)_\Omega = - \bigl(u_m^*, u^*_n\bigr)_\Omega = \delta_{mn}, 
    \qquad
    \bigl(u_m, u^*_n\bigr)_\Omega = 0.
    \label{eq_norm_u}
\end{align}

A renormalized sum over the eigenfrequencies~\eqref{eq_tilde_Omega} provides us with the Casimir energy of quantum fields in the corotating reference frame~\cite{Chernodub:2012ry, Chernodub:2012em, Flachi:2022hfj}:
\begin{align}
	E^{(\phi)}_{\rm rot}(\Omega) = \frac{\hbar}{2} \sideset{}{'} \sum_{m = 1}^\infty 
        \omega_m (\Omega) = - \hbar \frac{c_\phi^2 - \Omega^2 R^2}{48 c_\phi R}\,.
    \label{eq_E_zero_point}
\end{align}
The Dirichlet cut~\eqref{eq_cut} explicitly breaks the continuous rotational symmetry of the system. Consequently, the Casimir energy~\eqref{eq_E_zero_point} becomes sensitive to rotations, and it develops a nontrivial dependence on the angular frequency $\Omega$. The same result~\eqref{eq_E_zero_point} can be derived via a direct calculation of the Casimir energy~\cite{Chernodub:2012ry, Chernodub:2012em, Flachi:2022hfj} and via the Green's function approach~\cite{Chernodub:2012ry, Chernodub:2012em, Schaden:2012dp}. For completeness, we also provide an explicit calculation of the energy-momentum tensor of the rotating system in Appendix~\ref{app_energy_momentum_tensor}. In the absence of rotation, $\Omega = 0$, the energy of the zero-point fluctuations~\eqref{eq_E_zero_point} coincides with the Casimir energy of a static ring~\eqref{eq_E_Cas_static}.

Since we work at zero temperature, thermal fluctuations are absent, and the free energy $F^{(\phi)}_{\rm rot}$ reduces to the energy of the system $E^{(\phi)}_{\rm rot}$:
\begin{align}
	F^{(\phi)}_{\rm rot}(\Omega) \equiv E^{(\phi)}_{\rm rot}(\Omega) = - \frac{\hbar c_\phi}{48 R} + \frac{\hbar R}{48 c_\phi} \Omega^2\,.
    \label{eq_F_rot_zero_point}
\end{align}

The first term in Eq.~\eqref{eq_F_rot_zero_point} is the energy of the static system~\eqref{eq_E_Cas_static}. The second term is a rotational response of the Casimir energy. According to Eq.~\eqref{eq_J_def}, the zero-point fluctuations carry the angular momentum
\begin{align}
	J_\phi = - \frac{\hbar R}{24 c_\phi} \Omega\,,
    \label{eq_J_phi}
\end{align}
and possess the moment of inertia~\eqref{eq_I_def}:
\begin{align}
	I_\phi = - \frac{\hbar R}{24 c_\phi}\,.
    \label{eq_I_zero-point}
\end{align}

Four remarks on Eq.~\eqref{eq_I_zero-point} are in order. 

\vskip 1mm

(i) The moment of inertia of the zero-point fluctuations~\eqref{eq_I_zero-point} is a negative quantity. An intuitive understanding of this property follows from the fact that the renormalized zero-point energy on the ring takes a negative value~\eqref{eq_E_Cas_static} implying a negative response to rotation.

\vskip 1mm

(ii) The no-go argument of Section~\ref{sec_no_go} applies only to a thermal contribution to the moment of inertia. Contrary to the thermal part, which is a non-negative quantity~\eqref{eq_nonegative_I}, quantum vacuum fluctuations can provide a negative contribution to the renormalized moment of inertia~\eqref{eq_I_zero-point}. 

\vskip 1mm

(iii) The absolute value of the moment of inertia~\eqref{eq_I_zero-point} increases as the propagation velocity $c_\phi$ of the field $\phi$ slows down. This property should be particularly important in a medium where the excitations propagate slower than the speed of light, thus increasing the magnitude of the negative moment of inertia.

\vskip 1mm

(iv) The renormalized quantum contribution to the moment of inertia~\eqref{eq_I_zero-point} does not depend on the angular frequency~$\Omega$. 

\vskip 2mm

Finally, we use the Legendre transformation~\eqref{eq_Legendre} to represent the free energy~\eqref{eq_F_rot_zero_point} in the laboratory reference frame. The relevant thermodynamic variable is the angular momentum $J_\phi$, Eq.~\eqref{eq_J_phi}:
\begin{align}
	F^{(\phi)}_{\rm lab}(J_\phi) \equiv E^{(\phi)}_{\rm lab}(J_\phi) = - \frac{\hbar c_\phi}{48 R} - 12 \frac{c_\phi}{\hbar R} J_\phi^2\,.
    \label{eq_F_lab_zero_point}
\end{align}
It is evident that the mechanism that supports the negative moment of inertia~\eqref{eq_I_zero-point} relies on the fact that, in quantum field theory, the renormalized local energy density can take negative values.

\subsection{Time-crystalline ground state}

Now, let us consider a more realistic system by assuming that the ring is made of a classical material and, therefore, can be treated as a classical body with a mass $M$. The classical relativistic rotational energy of the ring in the corotating frame is: 
\begin{align}
	E^{\rm (cl)}_{\rm rot}(\Omega) \equiv F^{\rm (cl)}_{\rm rot}(\Omega) = M c \sqrt{c^2 - \Omega^2 R^2}\,.
    \label{eq_E_ring}
\end{align}

For a non-relativistic motion, Eq.~\eqref{eq_E_ring} reduces to the expected expression 
\begin{align}
	E^{\rm (cl)}_{\rm rot}(\Omega) = M c^2 -  \frac{I^{\rm (cl)}}{2} \Omega^2 + O(\Omega^4)\,, 
    \qquad 
    [\Omega R \ll c]\,,
\end{align} 
where the first term is the rest energy and 
\begin{align}
    I^{\rm (cl)} = M R^2\,,
    \label{eq_I_ring}
\end{align}
is the classical moment of inertia of the ring.  

The total free energy of the system is the sum of the mechanical classical energy of the ring~\eqref{eq_E_ring} and the renormalized energy of zero-point fluctuations of the quantum field~\eqref{eq_F_rot_zero_point}:
\begin{align}
	F_{\rm rot}(\Omega) = &\, F^{(\phi)}_{\rm rot}(\Omega) + F^{\rm{(cl)}}_{\rm rot}(\Omega) \nonumber\\
    = &\, - \frac{\hbar c_\phi}{48 R} + \frac{\hbar R}{48 c_\phi} \Omega^2 + M c \sqrt{c^2 - \Omega^2 R^2}\,.
    \label{eq_tF_ring}
\end{align}
We recall that our analysis is restricted to zero temperature, $T=0$.

Assuming a nonrelativistic rotation, $\Omega R \ll c$, and expanding the free energy~\eqref{eq_tF_ring}, we get:
\begin{align}
	F_{\rm rot}(\Omega) = & \, \Bigl(M c^2 - \frac{\hbar c_\phi}{48 R} \Bigr) 
    \label{eq_tF_series} \\
    & - \frac{1}{2} \Bigl(M R^2 - \frac{\hbar R}{24 c_\phi}\Bigr) \Omega^2 
     - \frac{M R^4}{8 c^2} \Omega^4 + \dots\,.\nonumber \\
    \equiv & \ {\rm const} - \frac{\kappa_2}{2} \Omega^2 - \frac{\kappa_4}{4} \Omega^4 + \dots,
     \qquad [\Omega R \ll c]\,.
     \nonumber
\end{align}
Remarkably, the corotating free energy~\eqref{eq_tF_series}, matches, up to higher $O(\Omega^6)$ powers in the angular velocity, our toy model~\eqref{eq_F_tc} that possesses time-crystalline ground states!

The quadratic coefficient in Eq.~\eqref{eq_tF_series}, $\kappa_2 \equiv I(\Omega = 0)$, is the net moment of inertia of the entire system at a vanishing angular velocity. It is given by the sum of the quantum contribution~\eqref{eq_I_zero-point}, which is independent of the angular velocity, and the classical contributions of the material ring:
\begin{align}
    \kappa_2 = I^{\rm (cl)}(\Omega=0) + I_\phi = M R^2 - \frac{\hbar R}{24 c_\phi}\,.
    \label{eq_I_net}
\end{align}
The quartic coefficient is always a positive quantity that ensures the stability of the ground state, 
\begin{align}
	\kappa_4 = \frac{M R^4}{2 c^2} > 0\,.
\end{align}

The total moment of inertia~\eqref{eq_I_net} takes a negative value, $I < 0$, provided the classical mass $M$ of the ring does not exceed the critical value $M_c$:
\begin{align}
    M < M_c = \frac{\hbar}{24 c_\phi R}\,.
    \label{eq_Mc}
\end{align}
Once condition~\eqref{eq_Mc} is satisfied, the static $\Omega = 0$ configuration of the ring becomes unstable. Instead, as anticipated from the analysis of Section~\ref{sec_negative_I}, the true ground state is not static. It is a time-crystalline state in which the ring rotates persistently with a nonzero angular frequency $\Omega_{\rm tc}$.

We introduce the normalized angular velocity $w$, the normalized angular momentum $j$, and the normalized free energies in the corotating, $f_{\rm rot}$ and laboratory, $f_{\rm lab}$, reference frames, respectively:
\begin{align}
    w = &\, \Omega \frac{R}{c}\,,
    \qquad \hskip 11mm
    j = J  \frac{c_\phi}{\hbar c}\,, 
    \label{eq_normalized_wjf} \\
    \qquad
    f_{\rm rot} = &\, F_{\rm rot} \frac{R c_\phi}{\hbar c^2}\,,
    \qquad 
    f_{\rm lab} = F_{\rm lab} \frac{R c_\phi}{\hbar c^2}\,,
    \nonumber
\end{align}

It is also convenient to express the mass of the ring $M$ in units of the critical mass~\eqref{eq_Mc}:
\begin{align}
	    \mu = \frac{M}{M_c} \equiv 24 \frac{M R c_\phi}{\hbar}\,.
        \label{eq_normalized_mu}
\end{align}
The time-crystalline phase is expected to emerge at $\mu {<} 1$, where the net moment of inertia~\eqref{eq_I_net} is negative.

In the normalized notations~\eqref{eq_normalized_wjf} and \eqref{eq_normalized_mu}, the free energy in the corotating reference frame~\eqref{eq_tF_ring},
\begin{align}
	f_{\rm rot}(w) = - \frac{1}{48} \frac{c_\phi^2}{c^2} + \frac{w^2}{48} + \frac{\mu}{24} \sqrt{1 - w^2}\,.
    \label{eq_tilde_f}
\end{align} 
gives us the angular momentum~\eqref{eq_J_def},
\begin{align}
	j(w) = - \frac{w}{24} + \frac{\mu}{24} \frac{w}{\sqrt{1 - w^2}}\,,
    \label{eq_j}
\end{align}
and leads, via the Legendre transform~\eqref{eq_Legendre}, to the expression for the free energy in the laboratory reference frame:
\begin{align}
	f_{\rm lab}(w) = - \frac{1}{48} \frac{c_\phi^2}{c^2} - \frac{w^2}{48} + \frac{\mu}{24} \frac{1}{\sqrt{1 - w^2}}\,,
    \label{eq_f}
\end{align}
written in terms of the normalized angular velocity $w$, Eq.~\eqref{eq_normalized_wjf}, and the normalized mass $\mu$ of the ring~\eqref{eq_normalized_mu}.

The thermodynamic quantities~\eqref{eq_tilde_f}, \eqref{eq_j}, \eqref{eq_f} correspond, respectively, to Eqs.~\eqref{eq_f_tilde}, \eqref{eq_j_omega}, \eqref{eq_f_j} of our simplified polynomial toy model discussed earlier in Section~\ref{sec_negative_I}. 

\begin{figure}[!htb]
\centering
  \includegraphics[width=0.9\linewidth]{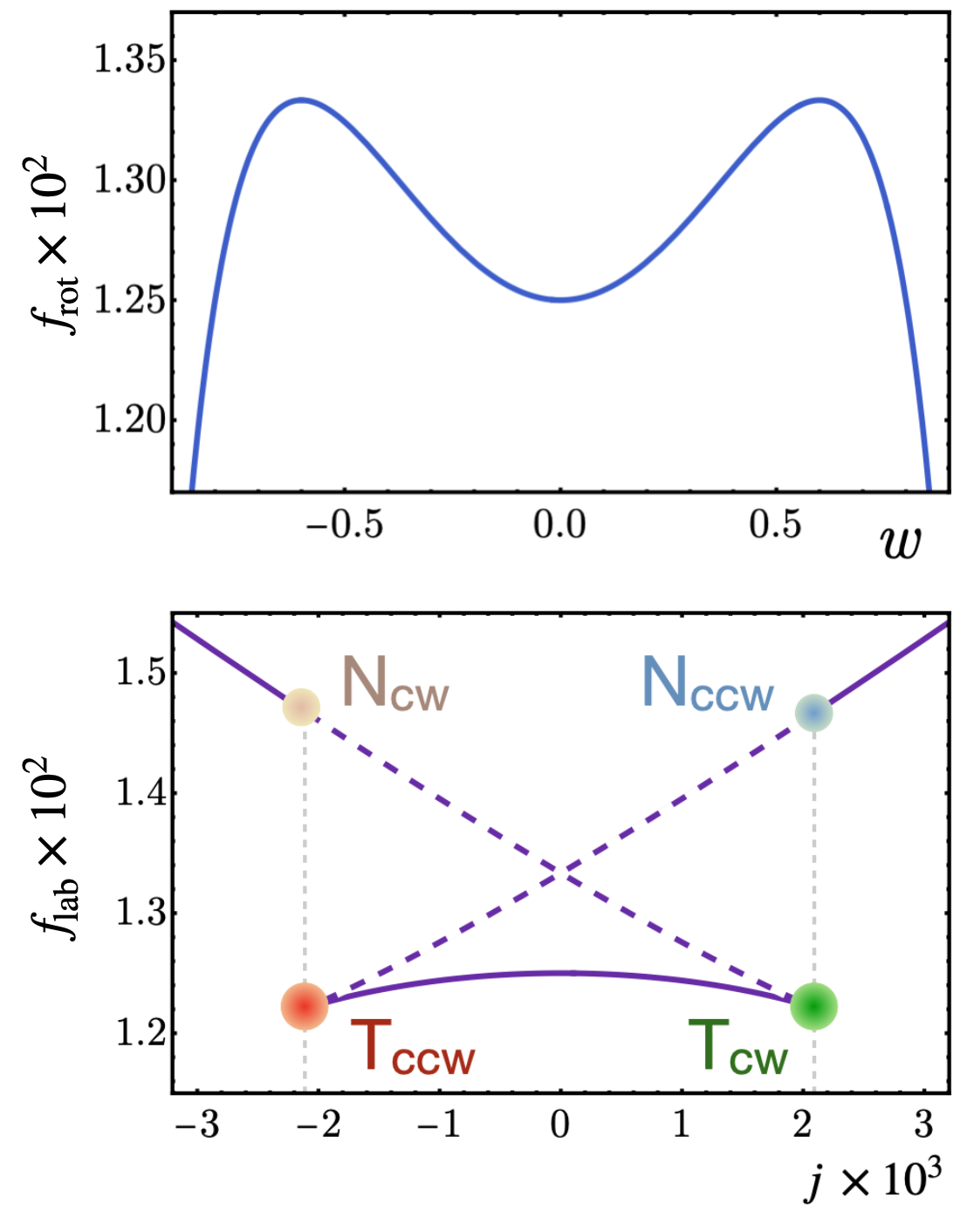}
  \caption{Thermodynamics of a rotating ring with a cut (shown in Fig.~\ref{fig_ring}) at the normalized mass~\eqref{eq_normalized_mu} of the material ring $\mu = 0.8$. The field propagates with the speed of light, $c_\phi = c$. (top) The normalized free energy in the corotating reference frame~\eqref{eq_tilde_f} as a function of the normalized angular frequency~$w$. (bottom) The normalized free energy in the laboratory frame~\eqref{eq_f} as a function of the normalized angular momentum~$j$. The notations are the same as in Fig.~\ref{fig_negative_thermodynamics}.}
  \label{fig_free_energies}
\end{figure}

The free energies in the corotating~\eqref{eq_tilde_f} and laboratory~\eqref{eq_f} frames are shown in Fig.~\ref{fig_free_energies}, respectively. At the qualitative level, they coincide with the free energies of our polynomial toy model shown in Fig.~\ref{fig_negative_thermodynamics}.
    
A time-crystalline ground state emerges when the mass of the ring falls below a critical threshold~\eqref{eq_Mc}, $M < M_c$, or, equivalently, at $\mu < 1$. The angular velocity and the angular momentum at the time-crystalline states ${\rm T}_{\rm ccw}$ and ${\rm T}_{\rm cw}$ can be deduced from the singular points of the multivalued free energy in the laboratory frame~\eqref{eq_f} expressed as a function of the angular momentum~\eqref{eq_j}:
\begin{align}
    w_{\rm tc} = &\, \pm \sqrt{1 - \mu^{2/3}}\,, 
    \label{eq_w_tc}\\
    j_{\rm tc} = &\, \mp \frac{1}{24} {\bigl(1 - \mu^{2/3} \bigr)}^{3/2}\,,
    \label{eq_j_tc}
\end{align}
where the normalized mass of the physical ring $\mu$ is defined in Eq.~\eqref{eq_normalized_mu}. In the time-crystalline state, the Dirichlet cut provides a classical observable of the rotational motion: its angular position changes periodically.

\begin{figure}[!htb]
\centering
  \includegraphics[width=0.95\linewidth]{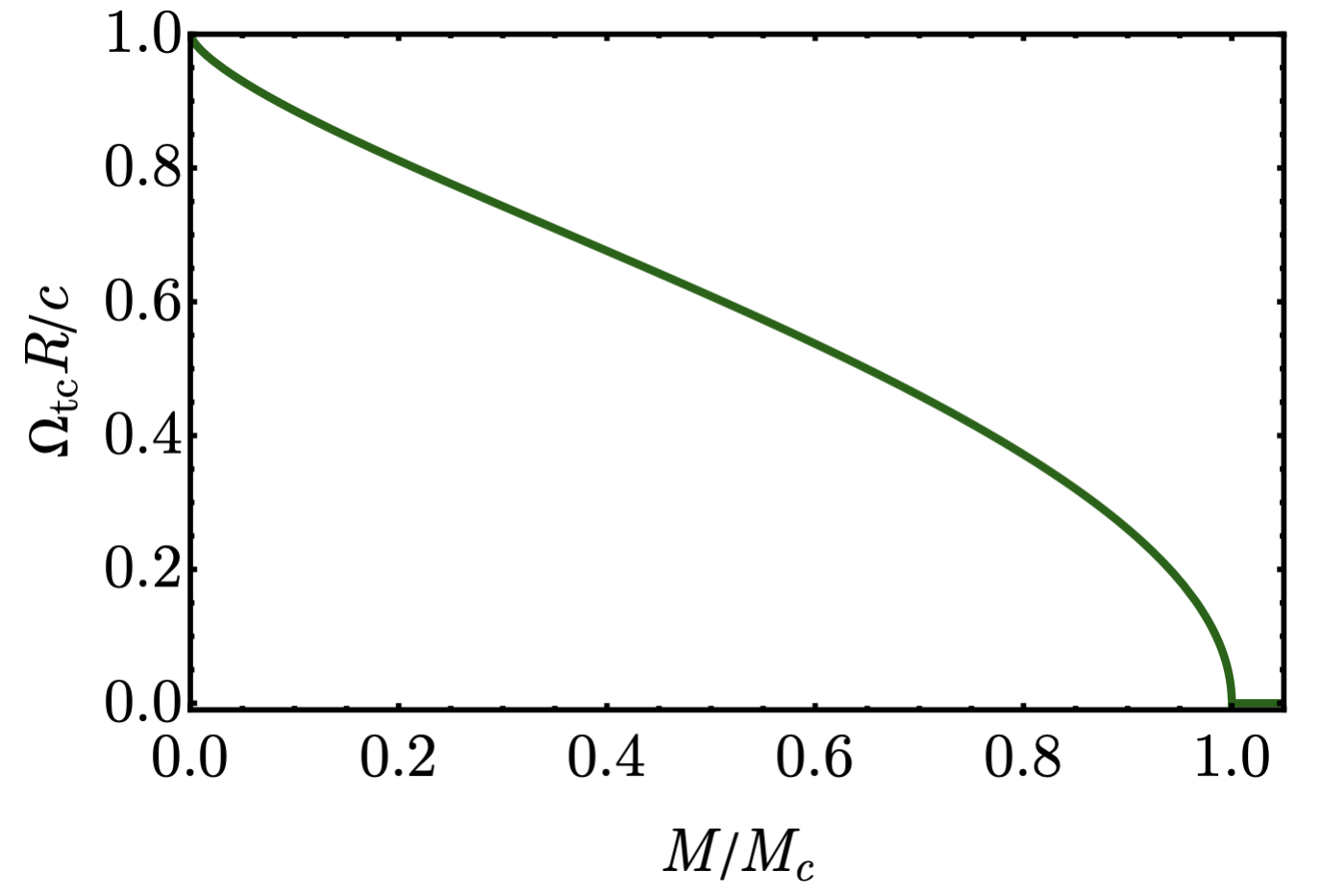}
  \caption{The normalized frequency of rotation $\omega_{\rm tc} = \Omega_{\rm tc} R/c$, Eq.~\eqref{eq_w_tc}, at a time-crystalline point ${\rm T}_{\rm ccw}$ as a function of the normalized classical mass $\mu = M/M_c$ of the ring~\eqref{eq_normalized_mu}.}
  \label{fig_ring_frequency}
\end{figure}

In Fig.~\ref{fig_ring_frequency}, we show the normalized angular frequency $w_{\rm tc} = \Omega_{\rm tc} R/c$ of the time-crystalline state ${\rm T}_{\rm ccw}$ as a function of the normalized mass of the ring~$\mu = M/M_c$. In the limit of a vanishing mass, $M \to 0^+$, the tangential velocity of the time-crystalline ground state approaches the speed of light, $w_{\rm tc} \to 1$. As the mass $M$ increases, the ground-state rotation gradually slows down, eventually vanishing at the critical mass, $M=M_c$. The time-crystalline ground state ceases to exist when the mass of the ring becomes too heavy, $M \geqslant M_c$.

For further convenience, we also give the normalized expressions~\eqref{eq_w_tc} and \eqref{eq_j_tc} in the explicit form:
\begin{align}
    \Omega_{\rm tc} = &\, \pm \frac{c}{R} {\Biggl[1 - {\biggl(24 \frac{M R c_\phi}{\hbar}\biggr)}^{\tfrac{2}{3}\,} \Biggr]}^{\tfrac{1}{2}}\,, 
    \label{eq_w_tc_complete}\\
    J_{\rm tc} = &\, \mp \frac{\hbar}{24} \frac{c}{c_\phi} {\Biggl[1 - {\biggl(24 \frac{M R c_\phi}{\hbar}\biggr)}^{\tfrac{2}{3}\,} \Biggr]}^{\tfrac{3}{2}}\,,
    \label{eq_j_tc_complete}
\end{align}
where we used Eqs.~\eqref{eq_normalized_wjf} and \eqref{eq_normalized_mu}.

\subsection{Stability of the time-crystalline ground state}
\label{sec_stability}

So far, we worked with an idealized physical setup of a ring made of a perfectly uniform and lossless medium. In this ideal case, the time-crystalline ground state necessarily emerges as soon as the ring mass remains below the critical value, $M < M_+ \equiv M_c$, or equivalently, $\mu < 1$. In a realistic system, however, the presence of arbitrarily small imperfections in the ring may lead to a Landau-type instability~\cite{Landau1941}, which may ultimately preclude the persistent ground-state rotation.

The instability occurs when the tangential velocity of the ring $v_\Omega = \Omega R$ exceeds the speed of the excitations $c_\phi$ in the material. Then, some excitation modes acquire negative energy in the corotating frame. The system can lower its energy by generating these excitations, thus reducing angular momentum from the persistent rotation and destabilizing the time-crystalline state.

In a static ring, there are two field modes that propagate in opposite directions with the same velocity. In a rotating ring, these modes are dragged by the rotating material in the direction of rotation. For a sufficiently fast rotation, $v_\Omega > c_\phi$, both branches have velocities of the same sign in the laboratory reference frame: $u_\pm = v_\Omega \pm c_\phi > 0$. The branch that is counter-propagating in the corotating frame becomes Doppler-shifted to a negative frequency in the laboratory frame so that the corresponding excitation carries negative energy with respect to the rotating state. Consequently, any weak coupling of the sound modes to boundaries or impurities in the material can cause a spontaneous production of such modes, consequently lowering the total energy and angular momentum of the system. Therefore, the regime $v_\Omega > c_\phi$ is not a stable equilibrium. It is a supercritical state that tends to relax through emission of the excitations.

The precursor of the instability is also clearly seen in our system. In the corotating frame, the eigenmodes appear as the standing-wave solutions~\eqref{eq_standing_wave}. In the laboratory frame, their Doppler-shifted eigenfrequencies correspond to laboratory-frame phase frequencies of the two traveling-wave components: $\omega^{(\pm)}_m = m (c_\phi \pm \Omega R)/(2 R)$, where $m = 1,2,3 \dots$. For a sufficiently fast rotation, $\Omega R > c_\phi$, the spectrum acquires the negative-frequency branch, $\omega^{(-)}_m < 0$, that triggers the instability. 

Summarizing, the time crystal is stable provided the tangential velocity of the ring in the time-crystalline state $v_{\rm tc} = \Omega_{\rm tc} R$ does not exceed the excitation velocity $c_\phi$:
\begin{align}
	|\Omega_{\rm tc}| R < c_\phi\,.
    \label{eq_condition_v_phi}
\end{align}
The very same inequality is required to ensure the existence of a stable co-rotating vacuum, with the eigenspectrum~\eqref{eq_tilde_Omega} bounded from below. This simple argument is valid regardless of the presence of a dissipative medium. 

The inequality~\eqref{eq_condition_v_phi} puts an additional bound on the time-crystalline frequency~\eqref{eq_w_tc_complete}. According to Fig.~\ref{fig_ring_frequency}, the stability of the time-crystalline state implies that the mass of the ring should be closer to the critical mass~\eqref{eq_Mc} that favors slower rotation.

Combining Eqs.~\eqref{eq_normalized_wjf}, \eqref{eq_w_tc}, and \eqref{eq_condition_v_phi}, we obtain the following stability window for the time-crystalline state in terms of the normalized ring mass $\mu$, Eq.~\eqref{eq_normalized_mu}:
\begin{align}
	\biggl(1 - \frac{c_\phi^2}{c^2} \biggr)^{3/2} < \mu < 1 \,.
    \label{eq_mu_bounds}
\end{align}
If the mass exceeds the upper bound in Eq.~\eqref{eq_mu_bounds}, the net moment of inertia~\eqref{eq_I_net} becomes positive, and, as a result, the time-crystalline state is no longer supported.

If the mass drops below the lower bound, then the tangential velocity of the permanently rotating time-crystalline state exceeds the speed of the excitations of the field $\phi$, thus rendering the time-crystalline state unstable against spontaneous production of the $\phi$~quanta. As a consequence, the system heats up, the positive contribution of the thermally excited $\phi$ modes to the moment of inertia eventually outweighs the negative zero-point contribution, and the total moment of inertia then becomes positive: the time-crystalline state ceases to exist.

The bound~\eqref{eq_mu_bounds} can also be rewritten in terms of the original quantities:
\begin{align}
	\frac{\hbar}{24 c_\phi R} \biggl(1 - \frac{c_\phi^2}{c^2} \biggr)^{3/2} \!\!\! = M_- < M < M_+ \equiv M_c = \frac{\hbar}{24 c_\phi R}\,.
    \label{eq_mass_bound}
\end{align}
The ring of the mass $M$ within this mass range should possess a stable time-crystalline ground state. 

Notice that within the stability window~\eqref{eq_mass_bound}, the angular momentum of the time-crystalline state~\eqref{eq_j_tc_complete} can be a fractional multiple of~$\hbar$. In particular, at the lower mass bound~\eqref{eq_mass_bound}, one gets the maximum values for the angular frequency~\eqref{eq_w_tc_complete} and the angular momentum~\eqref{eq_j_tc_complete}, respectively (see also Ref.~\cite{Schaden:2012dp}):
\begin{align}
    \Omega_{\rm tc} = \mp \frac{c_\phi}{R}\,,
    \qquad
	J_{\rm tc} = \pm \frac{\hbar}{24} \frac{c_\phi^2}{c^2}
    \qquad
    [{\rm for}\ M \to M_-]\,.
    \label{eq_J_Omega_c_phi}
\end{align}
If the field $\phi$ propagates with the speed of light, $c_\phi = c$, the lower mass bound vanishes, $M_-(c_\phi = c) = 0$, and the angular frequency and the angular momentum reach their respective maximal attainable, limiting values:
\begin{align}
	\Omega_{\rm tc} = \pm \frac{c}{R} 
    \qquad 
    J_{\rm tc} = \mp \frac{\hbar}{24}\,,
    \qquad
    [{\rm for}\ c_\phi = c, \ M \to 0]\,.
    \label{eq_Omega_J_maximal}
\end{align}

For the ring mass slightly lower than the upper mass bound, $M = M_+ - \delta M$ with $0 < \delta M \ll M_+$, the time-crystalline angular frequency is:
\begin{align}
	\Omega_{\rm tc} = 4 c \sqrt{\frac{c_\phi \delta M}{\hbar R}}  + \dots\,,
    \label{eq_Omega_tc_slow}
\end{align}
where the ellipsis denotes higher-order corrections in $\delta M$. Thus, by appropriately tuning the ring mass, one can achieve an arbitrarily small angular velocity in the time-crystalline ground state.

\subsection{Challenges in experimental realization}

In a medium, excitations propagate with velocities $c_\phi$ lower than the speed of light $c$. In metals, for example, electronic excitations travel with the Fermi velocity $v_F$, typically about two orders of magnitude smaller than $c$, while acoustic (sound) excitations propagate even slower. For instance, for clean copper, one has~\cite{AshcroftMermin1976, Forde2008, Overton1955}:
\begin{align}
	v_F \simeq 5 \times 10^{-3} c\,, 
    \qquad 
    v_s \simeq 1.3 \times 10^{-5} c\,.
    \label{eq_v_F_v_s}
\end{align}

For illustrative purposes, let us assume that the field $\phi$ represents an acoustic mode, which is, typically, the slowest gapless excitation in ordinary materials~\eqref{eq_v_F_v_s}. In application to our model, one should notice that the zero-point energy of phonon modes in realistic crystalline materials requires particular care, as continuum calculations of the phononic Casimir energy must distinguish between the microscopic bulk contribution and the boundary contribution arising from the presence of the cut. 

In quantum field theory calculations, the divergent bulk term is associated with a vacuum contribution, which is always subtracted via a regularization and subsequent renormalization. However, in crystals, the bulk contribution remains finite for a nonzero physical lattice spacing. Consequently, the bulk fluctuation energy of phonons contributes to the mass $M$ of the system and, in our case, depending on the ultraviolet cutoff imposed by the Debye wavelength, may lead to the violation of the time-crystalline condition~\eqref{eq_Mc}. Moreover, the bulk term may diverge in the continuum limit, implying that a finite zeta-regularized approach considered in our idealized model need not reproduce the complete microscopic energy of phonon fluctuations in realistic crystals~\cite{Graham2004}. Below, we disregard the contribution of the phonon modes to the ring mass $M$ and show that even in this case, the mass bound~\eqref{eq_mass_bound} is challenging to achieve at a practical level.

For example, consider a copper ring with the radius of one micrometer, $R \simeq 1\,\mu{\rm m}$ that possesses gapless phonon excitations propagating with the sound velocity~\eqref{eq_v_F_v_s}, $c_\phi = v_s$. To exhibit a time-crystalline behavior, the mass of the ring should not exceed a tiny fraction of the proton mass~\eqref{eq_Mc}, $M_c \simeq 6.7 \times 10^{-7} m_p$. Achieving a physically realistic mass scale therefore appears to require exceptionally low excitation velocities. While nearly flat-band systems~\cite{Bistritzer2011} and metamaterials~\cite{Oudich2024} could provide us with a promising route in this direction, the condition $c_\phi/c \ll 1$ makes the stability window~\eqref{eq_mass_bound} very narrow, thus posing an additional technological difficulty.

However, experimental realization appears more favorable in cold-atom systems. As a simplified approach, let us consider a Bose-Einstein condensate in a closed, toroidal ring-shaped cavity~\cite{Gupta2005, Ryu2007, Amico2022}. Assume that the ring hosts a sufficiently large single impurity that can flow freely in the condensate. In this setup, the massless propagating field $\phi$ corresponds to the sound mode of the condensate, while the cut in the ring can be associated with an impurity flowing in the condensate. The impurity plays the role of a reflective mirror for the sound mode. The only mechanical motion allowed in the system is thus the circular motion of the impurity. For simplicity, we neglect sound attenuation and boundary effects. 

The angular momentum carried by the condensate is vanishing. Thus, the mechanically rotating mass $M$ corresponds to that of the impurity rather than the entire condensate. The time-crystalline state then corresponds to a circular motion of the impurity in the ring cavity. 

The upper critical mass~\eqref{eq_Mc} of the impurity, in units of the proton mass $m_p$, is
\begin{align}
    \frac{M_c}{m_p} \simeq 2.6 \times {\left(\frac{1 \, {\rm mm/s}}{c_\phi}\right)} \left(\frac{1 \,\mu{\rm m}}{R}\right) \,.
    \label{eq_Mc_estimation}
\end{align}
Taking the radius of the ring $R \simeq 5 \mu\rm{m}$~\cite{Ryu2007} and typical sound velocity $c_\phi \equiv c_s \simeq 1 \, {\rm mm/s}$~\cite{Zaremba1998, Becker2008} one still gets a rather restrictive bound, $M_c \simeq 0.5 m_p$. However, if one assumes a slower sound propagation in the $c_s \simeq 0.1 \, {\rm mm/s}$ domain of velocities~\cite{Palan2022} and considers potentially challenging small radii of about $R \simeq 1\, \mu\rm{m}$, then the upper mass limit~\eqref{eq_Mc_estimation} becomes more reasonable, $M_c \simeq \, 26 m_p$, which corresponds to a more realistic multi-atomic impurity mirror.

A similar mechanism could potentially arise in non-Abelian quantum field theories. Recent first-principles lattice simulations of pure SU(3) Yang-Mills theory indicate that the deconfined gluon plasma exhibits a negative isothermal moment of inertia in a finite temperature window above the deconfinement transition~\cite{Braguta:2023tqz, Braguta:2023yjn}. This unexpected behavior suggests that the proposed mechanism may have a counterpart in a fundamental gauge theory, and, potentially, in quark-gluon plasma.

\section{Spontaneous breaking of time-translational symmetry}
\label{sec_spontaneous_T-breaking}

\subsection{No-go theorems}

Finally, we discuss the no-go theorems that rule out spontaneous breaking of the time-translational symmetry~\cite{Bruno2013, Nozires2013, Watanabe2015} and discuss their applicability to our model.

The arguments of Ref.~\cite{Bruno2013} are based on a perturbative analysis of the moment of inertia for a class of nonrelativistic many-particle quantum Hamiltonians with conventional (positive) kinetic terms and position-dependent interactions. However, these arguments cannot be applied to our system since the derivation of Ref.~\cite{Bruno2013} does not include the vacuum sector, which is essential in a relativistic field theory. 

The reasoning of Ref.~\cite{Nozires2013} is applied to a system of electric charges that respond to a background magnetic flux. These arguments cannot be directly extended to our electrically neutral system.

A theorem of Ref.~\cite{Watanabe2015} implies the absence of the macroscopic temporal order in a ground state in the thermodynamic limit of a quantum statistical system described by a time-independent local Hamiltonian. Formally, this particular theorem cannot be confronted with a single ring: the thermodynamic limit is inaccessible for a rotating ring at any fixed nonzero angular frequency $\Omega$ due to the causality (stability) constraint, $\Omega R < c_\phi$, that imposes an upper bound on the radius of the ring. A multi-ring case, for which a thermodynamic limit in a rotating state is well defined, will be discussed below. 

Another theorem of Ref.~\cite{Watanabe2015} states that any one-point function in a ground state determined by a time-independent local Hamiltonian should not depend on time even in a finite-size system. This theorem requires a detailed discussion.

In our case, the vacuum expectation value of the field indeed vanishes, $\langle\phi(x)\rangle = 0$, and, therefore, exhibits no temporal modulations. Moreover, the time-independence is also satisfied in a thermodynamic sense: as we show in Appendix~\ref{app_energy_momentum_tensor}, all components of the renormalized bulk energy-momentum tensor are time-independent quantities. Therefore, all thermodynamic quantities of the quantum subsystem, including energy and pressure as well as angular momentum and energy current densities, do not exhibit time oscillations in agreement with Ref.~\cite{Watanabe2015}. However, the expectation value of the squared scalar-field fluctuations, $\langle \phi^2(x) \rangle$, which is a one-point function of the composite operator\footnote{This expectation value can be computed via a renormalized Wightman function in the coinciding-point limit, given by Eq.~\eqref{eq_phi2_lab} of Appendix~\ref{app_energy_momentum_tensor}.}, depends explicitly on the time coordinate $t$, in the apparent conflict with the conclusions of the theorem of Ref.~\cite{Watanabe2015}. 

This contradiction can be resolved by noticing that the assumptions of the theorem of Ref.~\cite{Watanabe2015} do not apply to our quantum system on a classical material ring. The crucial condition of the applicability of the theorem is that the thermodynamic state of the quantum system is controlled by a time-independent Hamiltonian. At first sight, this theorem might still be relevant to the quantum field $\phi$, as its dynamics is described by a time-independent Lagrangian~\eqref{eq_L_Omega} associated with a time-independent Hamiltonian.\footnote{The Hamiltonian is given in Eqs.~\eqref{eq_H_rot} and \eqref{eq_H_rot_int} of Appendix~\ref{app_energy_momentum_tensor}.} However, the ground state of any system is determined not only by a Hamiltonian but also by the boundary conditions that constrain the physical degrees of freedom of the system.\footnote{While no boundary conditions are explicitly discussed in Ref.~\cite{Watanabe2015}, the requirement of their time-independence is readily apparent.} In our case, the boundary conditions are set by the classical Dirichlet cut, which experiences a circular, time-dependent motion in the time-crystalline ground state. Therefore, our semiclassical model falls outside the scope of the theorem~\cite{Watanabe2015}.

One can look to this reasoning from a different angle. The Dirichlet cut, which imposes the boundary condition on the quantum field, is a part of the classical subsystem. In a static state of the ring, the position of the classical cut is fixed in the laboratory reference frame. Consequently, the quantum subsystem, described by the time-independent Hamiltonian and the static boundary condition, is properly subjected to the theorem of Ref.~\cite{Watanabe2015}. However, a negative moment of inertia generated by the quantum fields makes the static state of the ring unstable with respect to angular perturbations caused by an exchange of the angular momentum with an external environment. These perturbations tend to set the entire system into rotational motion. Once the classical ring begins to rotate, the Dirichlet boundary condition imposed on the quantum field becomes explicitly time-dependent in the laboratory frame. From this moment, the no-go theorem of Ref.~\cite{Watanabe2015} can no longer be applied to the quantum subsystem of our mixed quantum-classical system. 

As the system develops the rotational instability further, the angular velocity of the ring increases until it reaches a minimum of the free energy at a non-zero angular frequency of one of the two time-crystalline states~\eqref{eq_w_tc}. In our model, these states are treated similarly to a ground state of a classical time-crystal model following Ref.~\cite{Shapere2012}.

Let us briefly extend our discussion to a fully quantum regime assuming, for a moment, that the quantum massless relativistic field in a ring-like cavity interacts with the heavy Dirichlet boundary associated with a massive quantum rotor. Obviously, this system is described by a common time-independent Hamiltonian to which the no-go theorem of Ref.~\cite{Watanabe2015} should now be fully applicable. 

Formally, one could argue that the no-go conclusion precludes the existence of the time-crystalline state because the free energy~\eqref{eq_f} can be regarded as a symmetric double-well functional of the angular momentum~\eqref{eq_j}. Following our experience in quantum mechanics, one could anticipate that the degeneracy of the clockwise rotating state $|{\mathsf{cw}}\rangle$ concentrated at the right well and the counterclockwise rotating time-crystalline state $|{\mathsf{ccw}}\rangle$ concentrated in the left well could be lifted via quantum tunneling. 

For a fully isolated ring-field system, rotational invariance puts these counter-rotating states in distinct conserved angular-momentum sectors. However, interaction with the environment may induce transitions between these states by exchange of angular momentum. As a result, one could then argue that the true ground state should be described by a symmetric combination of the two counter-rotating time-crystalline states described by the density matrix, $\rho_{\rm sym} = \tfrac{1}{2} (|{\mathsf{cw}}\rangle \langle {\mathsf{cw}}|  + |{\mathsf{ccw}}\rangle \langle {\mathsf{ccw}}|)$. In this symmetric state, the expectation value of the angular momentum, $\langle {\hat J} \rangle_{\rm sym} = {\rm Tr}\,(\rho_{\rm sym} {\hat J}) = 0$.

However, the above argument is incompatible with the very notion of spontaneous symmetry breaking, which is rigorously defined only in the thermodynamic limit. Below we recall how the global symmetries get spontaneously broken, taking, as an example, a ferromagnetic state in the Ising model. Then we come back to the spontaneous breaking of the time-translational symmetry in our semiclassical rotating ring system.

\subsection{Spontaneous ${\mathbb Z}_2$ symmetry breaking in the Ising model}

Consider, for example, a ferromagnet with $N$ spins described by the Ising Hamiltonian,
\begin{align}
	{\mathcal H}_{N,h} = {\mathcal H}_{N,0} - h {\mathcal M}_N\,,
    \label{eq_H_N_h}
\end{align}
where $h$ is a background magnetic field and
\begin{align}
	{\mathcal M}_N = \sum_{i = 1}^N s_i\,,
    \label{eq_M_N_h}
\end{align}
is the net magnetization of the spins. The zero-field Hamiltonian,
\begin{align}
    {\mathcal H}_{N,0} = - {\mathcal J} \sum_{\langle ij \rangle} s_i s_j\,,
    \label{eq_H_N_0}
\end{align}
describes the interaction of all nearest-neighbor spin pairs $\langle ij \rangle$ with the interaction energy $\mathcal J$. In the classical Ising model, the spins take values $s_i = \pm 1$, while in its quantum case, the spins are operators, $s_i = \sigma_i^z$. The thermodynamic averages, $\langle {\mathcal O} \rangle = {\rm Tr}\, (\rho_{N,h} {\mathcal O})$, are calculated with the help of the Gibbs density matrix $\rho_{N,h} = e^{- {\mathcal H}_{N,h}/T}/Z_{N,h}$ with $Z_{N,h} = {\rm Tr}\, e^{- {\mathcal H}_{N,h}/T}$.

At a vanishing external magnetic field~\eqref{eq_H_N_0}, the Ising Hamiltonian is invariant under a global ${\mathbb{Z}}_2$ spin flip that changes the sign of spins, $s_x \to - s_x$, at all sites $x$. Consequently, the finite-volume Gibbs ensemble always has a zero magnetization at a vanishing field $h = 0$, 
\begin{align}
    \langle {\mathcal M}_N \rangle_0 = {\rm Tr}\,(\rho_{N,0} {\mathcal M}_N) 
                                 = - {\rm Tr}\,(\rho_{N,0} {\mathcal M}_N) = 0\,, 
    \label{eq_magnetization_Gibbs}
\end{align}
because the density matrix stays invariant under the ${\mathbb{Z}}_2$ transformation, $\rho_{N,0} \to \rho_{N,0}$, while the total magnetization reverses its sign, ${\mathcal M}_N \to - {\mathcal M}_N$. The vanishing of the Gibbs-averaged magnetization~\eqref{eq_magnetization_Gibbs} is valid even below the Curie temperature, $T < T_C$, where the spin configurations are known to be ferromagnetically ordered. 

The Gibbs expectation value vanishes~\eqref{eq_magnetization_Gibbs} because for every configuration of spins with a net magnetization ${\mathcal M}_N$, there exists a spin configuration with an opposite magnetization $- {\mathcal M}_N$ that possesses exactly the same energy. In the finite-volume Gibbs average, the contributions of these spin partners cancel exactly. 

A correct way to determine the spontaneously broken state is to consider the system in the background of a very weak magnetic field $h$. The background field then removes the degeneracy between the ${\mathcal M}_N$ and $-{\mathcal M}_N$ ferromagnetic states and leads to a correct thermodynamic limit of the system. Indeed, below the Curie temperature, the zero-magnetization state ${\mathcal M}_N = 0$ is unstable with respect to a spontaneous magnetization along a positive or negative direction. The direction-dependent external magnetic field $h$ selects one of these orientations of the magnetization by making the other one less energetically favorable. The energy gap between the two oppositely oriented fully polarized spin states is $\Delta E = 2 N h$. The energy gap $\Delta E$ grows linearly with the number of spins $N$ in the thermodynamic limit, thus making one of the magnetization states strongly unfavorable with respect to the other one. Then we take a thermodynamic limit, $N \to \infty$, and remove the background field, $h \to 0$. The order of limits is important. 

It is convenient to define the magnetization per spin,
\begin{align}
	{\mathfrak m}_{N}(h) = \frac{1}{N} \langle {\mathcal M}_N \rangle_h\,.
    \label{eq_magnetization_per_spin}
\end{align}
The correct definition of spontaneous magnetization is then~\cite{Nishimori2010}:
\begin{align}
	{\mathfrak m} = \lim_{h \to 0^+} \lim_{N \to \infty} {\mathfrak m}_{N}(h)\,,
    \label{eq_magnetization_correct}
\end{align}
where we took a positive magnetization branch, $h > 0$. At a vanishing temperature, $T = 0$, the spontaneous polarization reaches its maximal value, ${\mathfrak m} = 1$.

Notice that the limits in Eq.~\eqref{eq_magnetization_correct} do not commute~\cite{Nishimori2010} because the opposite limit order,
\begin{align}
	\lim_{N \to \infty} \lim_{h \to 0^+}  {\mathfrak m}_{N}(h) = 0\,,
    \label{eq_magnetization_incorrect}
\end{align}
recovers the Gibbs result with zero magnetization~\eqref{eq_magnetization_Gibbs}.

\subsection{Spontaneous breaking of time translations}

We now apply this idea to our time-crystal model to establish whether it admits a state in which continuous time-translation symmetry is spontaneously broken. 

\begin{figure}
    \centering
    \includegraphics[width=0.75\linewidth]{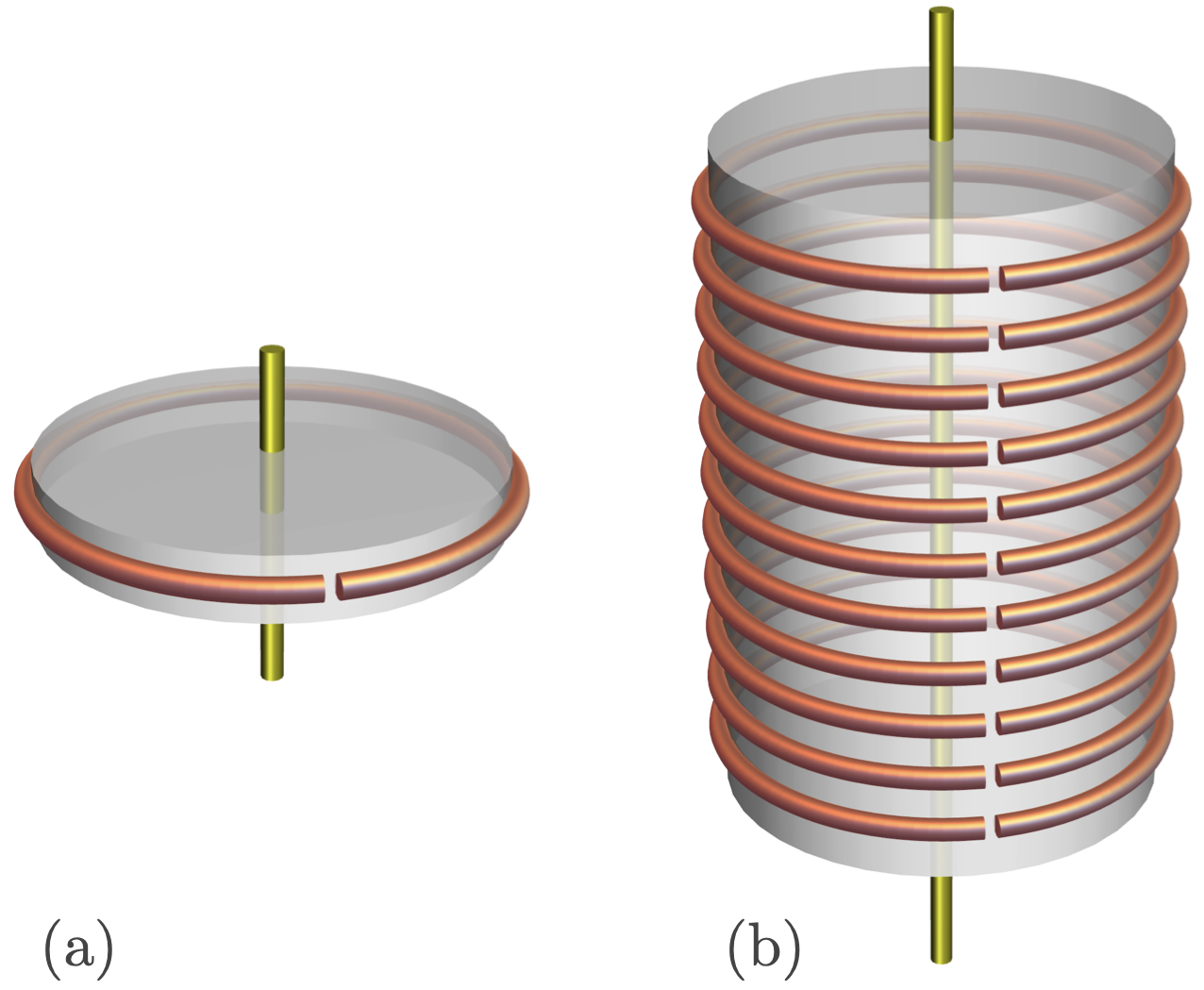}
    \caption{(a) A single ring and (b) multi-ring systems.}
    \label{fig_N_ring}
\end{figure}

As we discussed in Section~\ref{sec_free_energy}, the Hamiltonian of the system corresponds to the free energy in the laboratory reference frame, ${\mathcal H} \equiv F_{\rm lab}(J)$, with the canonical momentum given by the net angular momentum of the ring,~$J$. For simplicity, let us consider first a single ring as shown in Fig.~\ref{fig_N_ring}(a). Assume that the ring has a zero mass, $M=0$, implying that the ring itself carries no intrinsic mechanical angular momentum. In other words, the total angular momentum of the system arises entirely from the zero-point fluctuations of the scalar field, $J=J_\phi$.

To avoid irrelevant discussion on the stability of the time-crystalline ground state discussed in Section~\ref{sec_stability}, we assume that the massless scalar field $\phi$ propagates with the speed of light, $c_\phi = c$. Then the Hamiltonian is given by Eq.~\eqref{eq_F_lab_zero_point}:
\begin{align}
	{\mathcal H}_{0}(J) = - \frac{12 c}{\hbar R} J^2\,,
    \label{eq_H_J}
\end{align}
where we dropped out an inessential constant term. This Hamiltonian describes a limiting regime of a vanishingly small ring mass, $M \to 0$, in which the time-crystalline parameters approach their maximal values~\eqref{eq_Omega_J_maximal}.

The counterclockwise and clockwise time-crystalline ground states are reached when the massless ring rotates with the speed of light~\eqref{eq_w_tc} possessing the highest attainable angular momentum of zero-point fluctuations~\eqref{eq_Omega_J_maximal}. The pair of the rotating time-crystalline states corresponds to the spin-up, ${\mathcal M}$, and spin-down, $- {\mathcal M}$, ferromagnetic magnetizations in the Ising model. Extending the analogy further, we notice that the Hamiltonian~\eqref{eq_H_J} is invariant under the ${\mathbb Z}_2$ symmetry that reverses the directions of rotation, $J \to - J$. This symmetry corresponds to the spin-flip invariance of the Ising Hamiltonian~\eqref{eq_H_N_0}. Then, the single-ring Gibbs average of the angular momentum vanishes, $\langle J \rangle \equiv \langle \mathsf{s} | {\hat J} | \mathsf{s} \rangle = 0$, similarly to the vanishing Gibbs expectation value of the magnetization~\eqref{eq_magnetization_Gibbs} in the Ising model.

The thermodynamic limit of a single ring cannot be achieved while maintaining a finite angular velocity characteristic of the time-crystalline state. Indeed, causality requires the tangential velocity to satisfy $|\Omega| R < c$, implying that the angular velocity $\Omega$ must vanish as the ring radius $R$ tends to infinity. Therefore, to approach the thermodynamic limit of this semiclassical system, we consider a stack of $N$ parallel rings that share a common axis of rotation. The rings are rigidly connected to each other---for example, imposed on a (massless) solid cylinder as shown in Fig.~\ref{fig_N_ring}(b)---so that they can rotate with a common angular velocity $\Omega$. For simplicity, we assume that their cuts share the same angular coordinate $\theta_i = \theta(t)$ with $i = 1, \dots N$. We also assume that the rings are sufficiently well separated along the axis so that interactions between quantum fields $\phi$ of different rings can be neglected.

The static configuration of the $N$-ring system, $\theta_i = \theta_0 = {\rm const}$, is thermodynamically unstable against spontaneous rotation. At first sight, imposing an infinitesimal angular velocity on the initially stationary ring might seem a natural way to probe the associated spontaneous symmetry breaking, analogous to introducing a weak external magnetic field in the Ising model. However, this approach would make the analysis less precise since the instability develops via an exchange of angular momentum between the ring system and the environment, in contrast to externally imposed rotation of the rings. To resolve this subtle question in a controllable way, let us assume that the ring system can exchange angular momentum with a heavy classical rotor threaded on the same axis as the ring. The rotor, which can rotate independently from our ring system, plays a role of the external environment. Consequently, the rotor is characterized by a very large moment of inertia $I_{\rm env}$ that substantially exceeds the combined moment of inertia of the system of $N$ rings, $I_{\rm env} \gg I_{\rm rings}$.

In analogy with the orientation-dependent magnetic field $h$ that breaks the spin-flip symmetry in the Ising model below the Curie temperature~\eqref{eq_H_N_h}, we add a small {\it time-dependent} external perturbation to the angular coordinate $\Theta$ that specifies the orientation of the rotor:
\begin{align}
    \Theta(t) = \Theta_0 + \Omega_{\rm ext} t\,.
    \label{eq_Theta_t}
\end{align}
The perturbation~\eqref{eq_Theta_t} breaks the time-translational symmetry of the whole system. The magnitude of the perturbation is controlled by the parameter $\Omega_{\rm ext}$ that will be taken to zero at the end of the calculation.

Under the external perturbation~\eqref{eq_Theta_t}, the rotor acquires the angular momentum $J_{\rm tot} = I_{\rm env} \Omega_{\rm ext}$, while the ring system stays initially at rest with a vanishing angular momentum. Let us assume that after the exchange of the angular momentum between the $N$-ring system and the rotor environment, the rings acquire the angular momentum $J_N$. Owing to the associated conservation law, the environment (rotor) loses the same amount of angular momentum, $J_{\rm env} = J_{\rm tot} - J_N$. 

The rotational energy of the rotor is:
\begin{align}
	E_{\rm env} \equiv \frac{J_{\rm env}^2}{2 I_{\rm env}} = &\, - \Omega_{\rm ext} J_N  + \frac{I_{\rm env}}{2} \Omega_{\rm ext}^2 + \frac{J_N^2}{2 I_{\rm env}} \nonumber \\
    = &\, - \Omega_{\rm ext} J_N + \dots \,.
    \label{eq_E_env}
\end{align}
The ellipsis denotes the second and third terms in the first line of Eq.~\eqref{eq_E_env}, neither of which is essential for determining the ground-state value of $J_N$. The second term represents an additive constant independent of $J_N$, while the third  term can be neglected in the limit where the moment of inertia of the environment greatly exceeds that of the rings.

The linear term $-\Omega_{\rm ext} J_N$ in Eq.~\eqref{eq_E_env} establishes a coupling between the external time-dependent perturbation~\eqref{eq_Theta_t} and the ring system through the exchange of angular momentum with the environment. Crucially, $\Omega_{\rm ext}$ enters as an external parameter conjugate to the angular momentum of the rings $J_N$ without constraining their angular velocity.

The Hamiltonian of the $N$-ring system reads as follows:
\begin{align}
		{\mathsf H}_{\Omega_{\rm ext}} = {\mathsf H}_{0} - \Omega_{\rm ext} {\mathsf J}_N\,,
    \label{eq_J_Nring_Omega}
\end{align}
where 
\begin{align}
    {\mathsf J}_N = \sum_{i=1}^N J_i\,,
    \label{eq_J_Nring}
\end{align}
is the total angular momentum of the system and
\begin{align}
	{\mathsf H}_{0} = - {\mathsf K} \sum_{i=1}^N J_i^2
    \label{eq_H_Nring}
\end{align}
is the $N$-ring Hamiltonian in the absence of the external perturbation. Equations~\eqref{eq_J_Nring_Omega}, \eqref{eq_J_Nring} and \eqref{eq_H_Nring} are the $N$-ring counterparts of Eqs.~\eqref{eq_H_N_h}, \eqref{eq_M_N_h} and \eqref{eq_H_N_0} of the $N$-spin Ising model, respectively. The self-interaction energy ${\mathsf K} = 12 c/(\hbar R)$ in the single-ring Hamiltonian~\eqref{eq_H_Nring} plays a similar role to the spin interaction constant $\mathcal J$ on a nearest-neighbor link $\langle ij\rangle$ of the Ising Hamiltonian~\eqref{eq_H_N_0}.

Moreover, the term $- \Omega_{\rm ext} {\mathsf J}_N$ in the $N$-ring Hamiltonian~\eqref{eq_J_Nring_Omega} is a rotational equivalent of the term $- h {\mathcal M}_N$ in the $N$-spin Ising Hamiltonian~\eqref{eq_H_N_h}. In other words, the rotational coupling of the angular frequency parameter $\Omega_{\rm ext}$ of the external rotational perturbation~\eqref{eq_Theta_t} with the net angular momentum ${\mathsf J}_N$ of the $N$-ring system is analogous to the interaction of the external magnetic field $h$ and the net magnetization ${\mathcal M}_N$ of its $N$-spin counterpart. The absence of inter-ring interactions considerably simplifies the analysis of the rotating system~\eqref{eq_J_Nring_Omega} compared with that of its spin counterpart~\eqref{eq_H_N_h}. 

At zero temperature, the zero-angular-momentum state ${\mathsf J}_N = 0$ of the $N$-ring system is unstable with respect to a spontaneous rotation in a clockwise or a counterclockwise direction. Similarly to the Ising model, a weak time-dependent angular perturbation~\eqref{eq_Theta_t} selects one of these rotational directions by making the other one less energetically favorable. In terms of our toy model discussed in Section~\ref{sec_negative_I}, the sign of the external perturbation~$\Omega_{\rm ext}$ selects one of the two oppositely rotating states as illustrated in Fig.~\ref{fig_negative_thermodynamics}. The energy gap between the two rotating time-crystalline states is, in a linear order, 
\begin{align}
	\Delta E = - \Omega_{\rm ext} \bigl({\mathsf J}_{\rm tc} - (- {\mathsf J}_{\rm tc})\bigr) 
             \equiv (N/12) \hbar \Omega_{\rm ext}\,. 
    \label{eq_Delta_E}
\end{align}
The energy gap $\Delta E$ grows linearly with the number of rings $N$ in the thermodynamic limit, thus making one of the rotating states strongly unfavorable with respect to the other one. 

In analogy with Eq.~\eqref{eq_magnetization_per_spin}, we define the angular momentum per ring:
\begin{align}
	{\mathsf j}_{N}(\Omega_{\rm ext}) = \frac{1}{N} \langle {\mathsf J}_N \rangle_{\Omega_{\rm ext}}\,.
    \label{eq_j_per_ring}
\end{align}
Consider the positive rotational branch with $\Omega_{\rm ext} > 0$ that selects the clockwise time-crystalline state ({\it cf.} Fig.~\ref{fig_negative_thermodynamics}). Analogously to the magnetization relation~\eqref{eq_magnetization_correct}, we first take a thermodynamic limit, $N \to \infty$. This limit makes the thermodynamic weight of the counterclockwise rotating state negligible with respect to the weight of the clockwise rotating state. Next, we remove the background time-dependent perturbation~\eqref{eq_Theta_t}, $\Omega_{\rm ext} \to 0$, and obtain the spontaneous angular momentum per ring:
\begin{align}
	{\mathsf j} = \lim_{\Omega_{\rm ext} \to 0^+} \lim_{N \to \infty} {\mathsf j}_{N}(\Omega_{\rm ext}) = J_{\rm tc} = \frac{\hbar}{24}\,.
    \label{eq_J_tc_correct}
\end{align}
The last relation implies that all rings possess the same angular momentum, with every ring appearing in its thermodynamic time-crystalline ground state~\eqref{eq_Omega_J_maximal}. The result~\eqref{eq_J_tc_correct} has a direct analogue in a $T=0$ Ising system, namely, the spontaneous magnetization per spin, ${\mathfrak m} = 1$, where each spin is polarized in the same direction. The order of limits in Eq.~\eqref{eq_J_tc_correct} is essential.

The same reasoning applies to modes propagating at subluminal velocities $c_\phi < c$ on a ring of finite mass $M$. The corresponding Hamiltonian takes a more complicated form dictated by the free energy in the laboratory frame~\eqref{eq_f}, instead of the simple quadratic expression~\eqref{eq_H_J}. The precise form of the Hamiltonian affects only the explicit expression of the energy gap~\eqref{eq_Delta_E}, which remains positive and divergent in the infinite-volume limit, $N \to \infty$. Thus, the generality of our derivation implies that our conclusions remain unchanged for a finite-mass multi-ring system.

Since the multi-ring system has no intrinsic spins, the angular momentum can only be carried by the orbital degrees of freedom associated with the physical rotation of the rings. Thus, a nonzero expectation value of the angular momentum~\eqref{eq_J_tc_correct} implies a non-vanishing angular velocity of the ring, $\Omega_{\rm tc} = c/R$. In other words, the system breaks spontaneously the time-translation symmetry in its thermodynamic ground state. 

\subsection{Long-range time-crystalline order}

\subsubsection{A formal definition of a time crystal}

Now let us come back to the definition of time crystal of Ref.~\cite{Watanabe2015}. This work considers a bulk operator integrated over the volume $V$ of a $d$-dimensional system:\footnote{Below, we use different notations than those of Ref.~\cite{Watanabe2015}.}
\begin{align}
	{\hat\Psi}(t) = \int d^d x \, {\hat\psi}({\boldsymbol{x}},t) 
    \equiv e^{i {\hat H}t/\hbar} {\hat\Psi}(0) e^{- i {\hat H}t/\hbar}\,,
    \label{eq_Psi}
\end{align}
where ${\hat\psi}({\boldsymbol{x}},t)$ is a local operator. The last relation in Eq.~\eqref{eq_Psi} is the Heisenberg evolution of ${\hat\Psi}$ dictated by the Hamiltonian ${\hat H}$ of the system. 

In Ref.~\cite{Watanabe2015}, a time-crystalline state is identified with the existence of a long-range temporal order in a thermodynamic limit of the system. This definition requires the existence of a local operator $\hat \psi = \hat \psi(x,t)$ such that the two-point full correlation function of two time-separated bulk-averaged operators~\eqref{eq_Psi},
\begin{align}
	\lim_{V\to \infty} \frac{1}{V^2} \langle {\hat\Psi}(0) {\hat\Psi}(t) \rangle = f(t)\,, 
    \label{eq_LRTO}
\end{align}
is a nonconstant periodic function of time, $f = f(t)$. The long-range temporal order of a time-crystalline state has a natural analogy with the long-range (spatial) order that characterizes a spatially ordered state of matter over arbitrarily large distances~\cite{Yang1952}. The correlation function in Eq.~\eqref{eq_LRTO} is the full, unsubtracted two-point correlator.

In Ref.~\cite{Watanabe2015}, it was also shown that for any local operator $\hat\psi$, the correlation function~\eqref{eq_LRTO} of bulk-averaged operators~\eqref{eq_Psi} should be independent of time in the thermodynamic limit. This observation led the authors of Ref.~\cite{Watanabe2015} to conclude that time crystals cannot exist in thermodynamic equilibrium.

Let us now examine how the definition~\eqref{eq_LRTO} of a time crystal applies to our system.

\subsubsection{A single ring, $N =1$}

First, let us consider a single ring, $N = 1$, illustrated in Fig.~\ref{fig_N_ring}(a). We choose a particular form of the local operator, 
\begin{align}
    \hat\psi_1(\theta,t) = \hat{\phi}^2_1(\theta,t) \cos \theta\,,
    \label{eq_psi_l}
\end{align}
defined in terms of the quantum field $\hat{\phi}_1 = \hat{\phi}_1(\theta,t)$ in the laboratory reference frame. The subscript ``1''  indicates that the operator is associated with a single ring. The product of the local $\hat{\phi}_1$ operators is understood as a point-split regularized and renormalized composite operator. 

The corresponding volume-integrated operator~\eqref{eq_Psi} is:
\begin{align}
	{\hat\Psi}_1(t) = R \int_0^{2 \pi} d \theta  \,\hat{\phi}^2_1(\theta,t) \cos \theta\,,
     \label{eq_Psi_def}
\end{align}
where the volume element is $d V = R d \theta$. The integral~\eqref{eq_Psi_def} gives us the first angular Fourier component of the renormalized field variance~\eqref{eq_psi_l}.

The expectation value of the operator~\eqref{eq_Psi_def}, normalized by the one-dimensional volume of the ring, $V_1 = 2 \pi R$, can be obtained straightforwardly from the Wightman function~\eqref{eq_phi2_lab} calculated in Appendix~\ref{app_energy_momentum_tensor}:
\begin{align}
	\frac{1}{V_1} \langle {\hat\Psi}_1(t) \rangle_1 = - \frac{\hbar}{4 \pi c_\phi} \cos(\Omega_{\rm tc} t)\,,
    \label{eq_Psi_1_vev}
\end{align}
where the expectation value is taken over the ground state $|0_1 \rangle$ of the single ring, $\langle \dots \rangle_1 \equiv \langle 0_1 |\dots |0_1 \rangle$ and we set the initial position of the ring cut to zero, $\theta_0 = 0$.

Notice that the one-point expectation value~\eqref{eq_Psi_1_vev} of the composite operator~\eqref{eq_Psi_def} remains free of ultraviolet divergences, despite being proportional to the correlation function $\hat\phi(x)\hat\phi(x')$ of two elementary operators in the coincidence limit $x'\to x$. Moreover, the oscillations~\eqref{eq_Psi_1_vev} remain finite in the infrared limit, being independent of the volume of the one-ring system.

Remarkably, the expectation value~\eqref{eq_Psi_1_vev} oscillates periodically with the period
\begin{align}
	T_{\rm tc} = \frac{2 \pi}{|\Omega_{\rm tc}|}\,,
    \label{eq_T_tc}
\end{align}
given by the time-crystalline frequency~\eqref{eq_w_tc_complete}, $\Omega = \Omega_{\rm tc}$. The physical picture is consistent with the spontaneous breaking of the time-translational symmetry in the thermodynamic ground state.

In order to probe the existence of a long-range temporal order in the ground state of a rotating ring, one should calculate the two-point correlation function~\eqref{eq_LRTO}. In general, this function has a rather complicated form due to the presence of the cosine factor in the operator~\eqref{eq_Psi_def}. However, the derivation simplifies substantially in the limit of a slow rotation, $\Omega_{\rm tc} R \ll c_\phi$, which is realized when the ring mass $M$ appears to be slightly below the critical value~\eqref{eq_Omega_tc_slow}. Then, the leading contribution to the two-point function in a single ring, $N=1$, can be expressed analytically:
\begin{align}
	\frac{1}{V^2_1} \langle {\hat \Psi}_1(0)  {\hat \Psi}_1(t)\rangle_1 = \frac{\hbar^2}{16\pi^2 c_\phi^2} 
    \cos(\Omega_{\rm tc} t) g\bigl( e^{i c_\phi t/R} \bigr)\,,
    \label{eq_two_point}
\end{align}
where
\begin{align}
   g(z) = 3 + 3 z - 2 (z - z^{-1}) \ln (1 - z)\,.
   \label{eq_f_z}
\end{align}
A derivation of Eq.~\eqref{eq_two_point} is given in Appendix~\ref{app_energy_momentum_tensor}.

\begin{figure}[!htb]
\centering
  \includegraphics[width=0.95\linewidth]{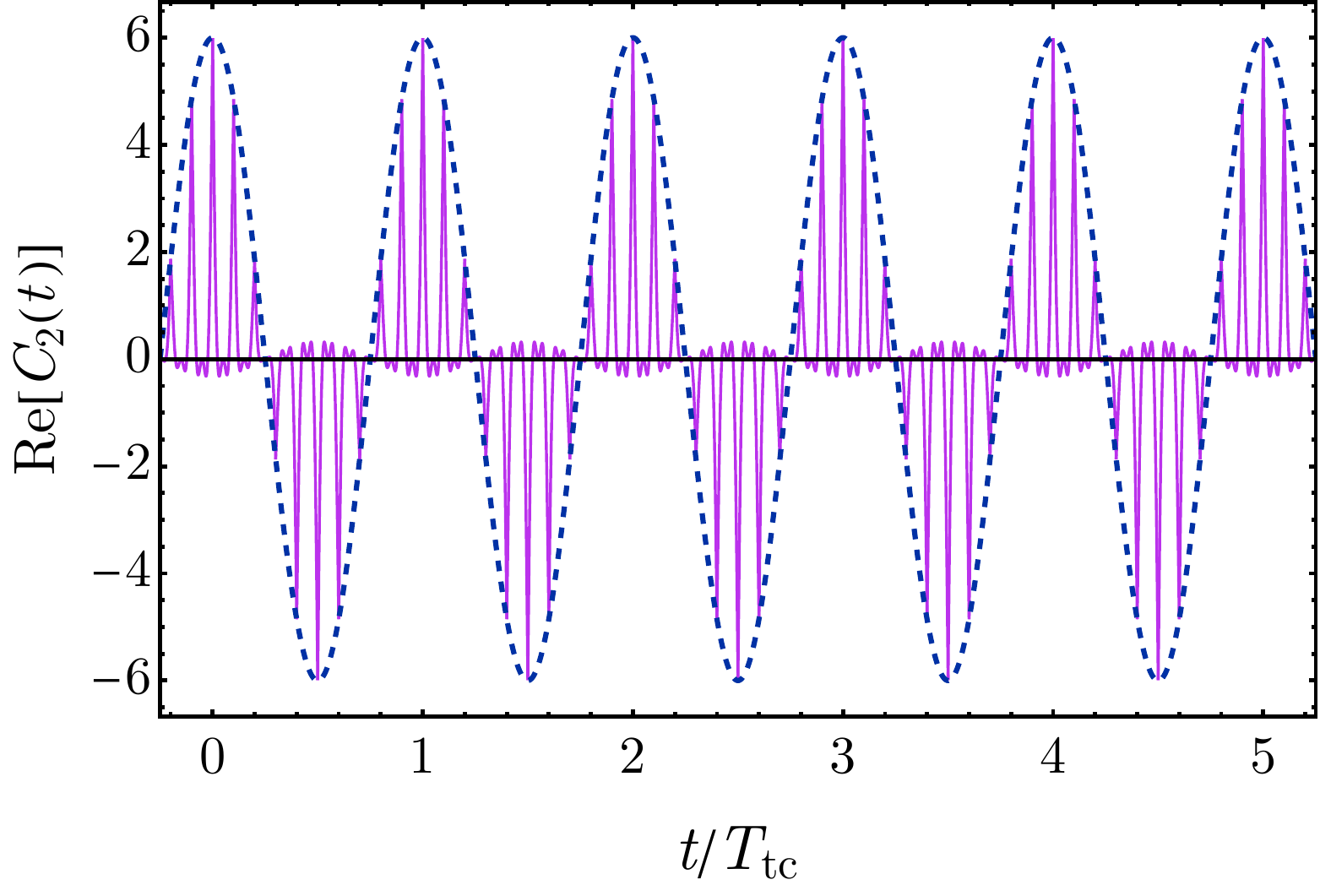}\\[2mm]
  \includegraphics[width=0.95\linewidth]{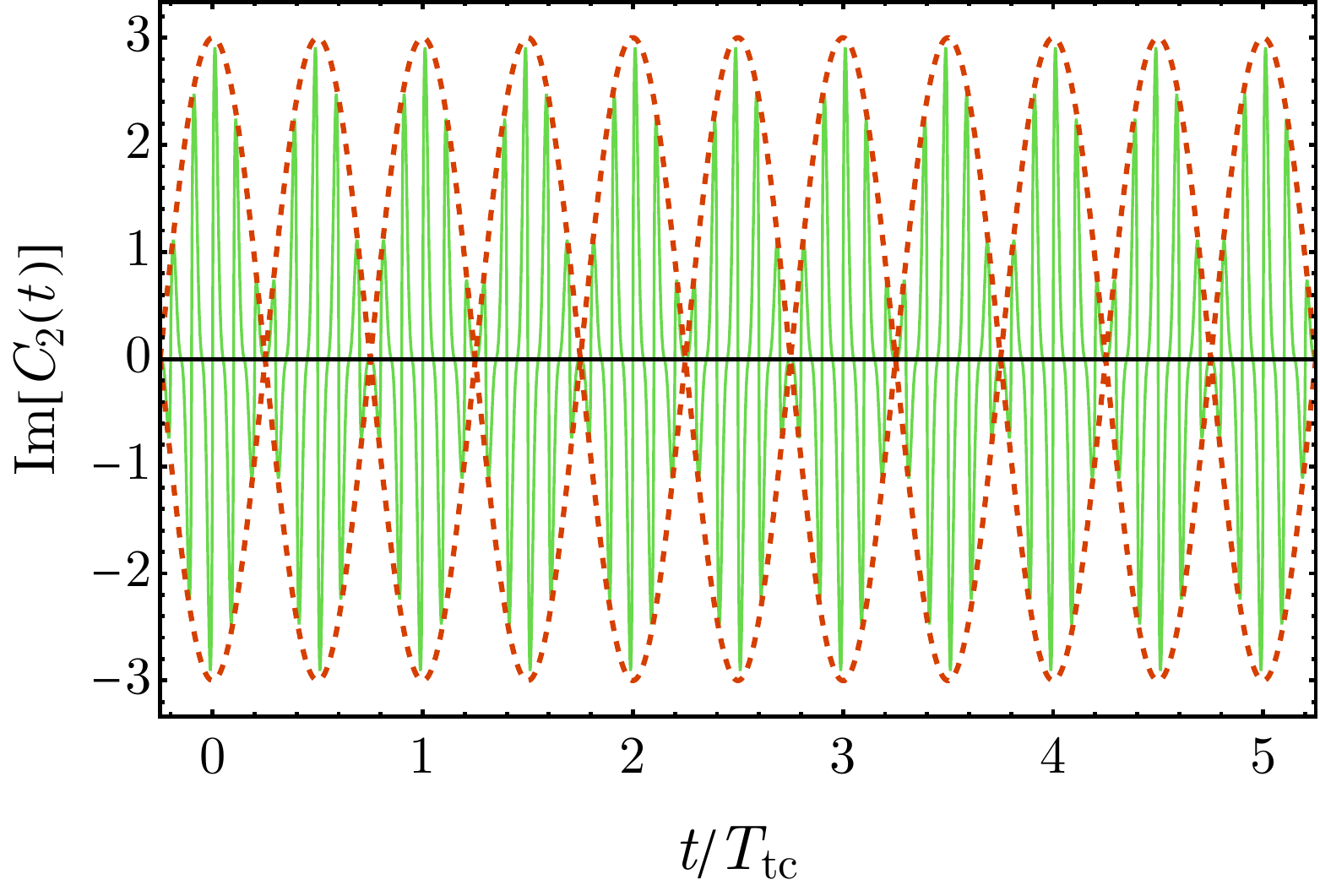}
  \caption{The real part (top) and the imaginary part (bottom) of the normalized~\eqref{eq_C2_def} two-point correlation function~\eqref{eq_LRTO}, shown by the solid lines, in a ground state of a single ring at the time-crystalline frequency $\Omega_{\rm tc} = 0.1 c_\phi/R$. The time coordinate $t$ is expressed in units of the time-crystalline period~\eqref{eq_T_tc}. The envelopes of the oscillations, shown by the dashed lines, are given by the appropriately rescaled one-point function~\eqref{eq_Psi_1_vev}. The figure illustrates the leading slow-rotation result of Eqs.~\eqref{eq_two_point} and \eqref{eq_f_z}.}
  \label{fig_C2}
\end{figure}

The normalized correlation function~\eqref{eq_two_point},
\begin{align}
	C_2(t) = \frac{\langle {\hat \Psi}(0)  {\hat \Psi}(t)\rangle}{\langle {\hat \Psi}(0)\rangle^2}\,,
    \label{eq_C2_def}
\end{align}
is shown, for a single ring, in Fig.~\ref{fig_C2}. One can immediately identify two distinct oscillatory modes: a fast mode and a slow mode.

The fast mode, characterized by the period
\begin{align}
    T_{\rm wave} = \frac{2 \pi R}{c_\phi}\,,
    \label{eq_T_wave}
\end{align}
is related to the oscillations of a lowest-frequency standing wave in the ring that also exists in a static state of the ring. This mode is picked by the correlator~\eqref{eq_C2_def} due to the cosine multiplier in the local operator~\eqref{eq_psi_l}. In the volume-integrated operator~\eqref{eq_Psi_def}, the cosine acts as a projector that dominantly selects, in a non-rotating or slowly rotating state, the longest standing-wave modes of the system. The fast mode is evidently not related to the time-crystalline state of the system.

The slow mode, characterized by the long time-crystalline period $T_{\rm tc}$, Eq.~\eqref{eq_T_tc}, modulates the faster oscillations of the field $\phi$, with $T_{\rm tc} \gg T_{\rm wave}$. This mode reflects the underlying time-crystalline state associated with the steady rotation of the ring.

\subsubsection{Thermodynamic limit, $N \to \infty$}

The long-range time-crystalline order~\eqref{eq_LRTO} is determined in the thermodynamic limit, where the volume of the system tends to infinity, $V \to \infty$. As we already mentioned, this limit cannot be taken for a single ring at a finite angular velocity, since increasing the system size $V_1 = 2 \pi R$ necessarily requires increasing the ring radius $R$. The causality (stability) constraint, $\Omega R < c_\phi$, then forces the angular velocity $\Omega$ to vanish as $R \to \infty$.

To formulate the thermodynamic limit, let us again consider the system of $N$ identical rings as shown in Fig.~\ref{fig_N_ring}(b). The rings, rigidly coupled to each other, can rotate collectively with the same angular frequency $\Omega$ about a common axis. The thermodynamic limit is then achieved by taking $N \to \infty$ at a fixed finite radius $R$, such that the total volume diverges, $V_N=2\pi RN\to\infty$. This limit allows, at the same time, to respect the causality at a finite angular frequency $\Omega \neq 0$.

In the multi-ring system, the volume-integrated operator~\eqref{eq_Psi} is given by the sum over single-ring operators, 
\begin{align}
	{\hat\Psi}(t) = &\, \sum_{i=1}^N {\hat\Psi}_i(t)\,,
    \label{eq_Psi_total} \\
	{\hat\Psi}_i(t) = & \, R \int_0^{2 \pi} d \theta  \,\hat{\phi}^2_i(\theta,t) \cos \theta\,, \qquad i = 1,\dots, N\,,
     \label{eq_Psi_N}
\end{align}
where the field $\phi_i$ is attributed to the $i$-th ring.

Since the fields $\phi_i$ of the distinct rings do not interact with each other, the ground state $| 0 \rangle_N$ of the $N$-ring system is factorized into the direct product of the ground states $| 0_i \rangle$ of the individual rings, 
\begin{align}
	| 0 \rangle_N = \bigotimes_{i=1}^{N} | 0_i \rangle\,.
    \label{eq_vac_N}
\end{align}

In the ground state~\eqref{eq_vac_N}, the expectation value $\langle {\hat\Psi}_N(t) \rangle_N \equiv \langle 0 | {\hat\Psi}_N(t) | 0 \rangle_N $ decomposes into a sum over the single-ring operators~\eqref{eq_Psi_N} that have identical values, $\langle {\hat\Psi}_N(t) \rangle_N = N \langle {\hat\Psi}_1(t) \rangle_1$. Remarkably, the volume-normalized expectation value of the operator~\eqref{eq_Psi_total} stays finite in the thermodynamic limit, $N \to \infty$:
\begin{align}
	\lim_{N \to \infty} \frac{1}{V_N} \langle {\hat\Psi}_N(t) \rangle_N = - \frac{\hbar}{4 \pi c_\phi} \cos(\Omega_{\rm tc} t)\,.
    \label{eq_Psi_N_vev}
\end{align}
The oscillatory behavior of the multi-ring system~\eqref{eq_Psi_N_vev} is identical to that of the scalar field in a single ring~\eqref{eq_Psi_1_vev}. Thus, in the thermodynamic limit, the expectation value of the volume-integrated components of the scalar field fluctuations, given by Eqs.~\eqref{eq_Psi_total} and \eqref{eq_Psi_N}, exhibits persistent oscillations~\eqref{eq_Psi_N_vev} with the characteristic time-crystalline period~\eqref{eq_T_tc}. 

Let us now examine whether the rotating $N$-ring system exhibits long-range temporal order~\eqref{eq_LRTO}. In the ground state~\eqref{eq_vac_N}, the full correlator decouples into two contributions coming from a two-point correlation function within a single ring and a product of one-point functions corresponding to different rings, respectively:
\begin{align}
    &  \langle {\hat\Psi}(0) {\hat\Psi}(t) \rangle_N = \sum_{i=1}^N \langle {\hat\Psi}_i(0) {\hat\Psi}_i(t) \rangle
    + \sum_{\stackrel{i,j=1}{i \neq j}}^N \langle {\hat\Psi}_i(0) \rangle \langle {\hat\Psi}_j(t) \rangle \nonumber\\
    & \qquad \equiv N \langle {\hat\Psi}(0) {\hat\Psi}(t) \rangle_1 
    + N (N-1) \langle {\hat\Psi}(0) \rangle_1 \langle {\hat\Psi}(t) \rangle_1\,,
\end{align}
These contributions come with different weights. In the infinite-volume limit, $N \to \infty$, the genuine two-point single-ring correlation function vanishes in agreement with the statement of Ref.~\cite{Watanabe2015}. However, the full connected correlation function still acquires a nontrivial contribution from the product of the one-point functions that survives in the thermodynamic limit:
\begin{align}
	\lim_{V_N\to \infty} \frac{1}{V^2_N} \langle {\hat\Psi}(0) {\hat\Psi}(t) \rangle_N 
    = &\, \frac{1}{V_1^2} \langle {\hat\Psi}(0) \rangle_1 \langle {\hat\Psi}(t) \rangle_1 \nonumber\\
    = &\, \frac{\hbar^2}{16 \pi^2 c_\phi^2} \cos(\Omega_{\rm tc} t)\,. 
    \label{eq_LRTO_N_ring}
\end{align}
Thus, the connected two-point function exhibits the oscillatory time dependence with the time-crystalline period~\eqref{eq_T_tc}. This result implies that our semiclassical multi-ring system possesses a long-range time order in the thermodynamic limit in agreement with the definition of Eq.~\eqref{eq_LRTO}. One can check that if one reintroduces the initial position of the cut position $\theta_0$ and averages over it, then the one-point function~\eqref{eq_Psi_N_vev} vanishes, while the averaged two-point correlator~\eqref{eq_LRTO_N_ring} still stays nonzero and oscillates with the angular frequency $\Omega_{\rm tc}$.

Taken together, these results reveal the essential feature that allows our semiclassical system to confront the no-go theorem on the existence of quantum time crystals~\cite{Watanabe2015}: the existence of a time-dependent, oscillatory one-point function~\eqref{eq_Psi_1_vev}, whose contribution to the full two-point correlator~\eqref{eq_LRTO} remains finite and oscillatory in the thermodynamic limit. Whether this temporal order survives quantization of the mechanical rotation of the ring remains to be established.

\section{Conclusions}

We introduced an idealized model consisting of coupled classical and quantum relativistic subsystems that can experience a collective rotational motion. While we allow the system to exchange angular momentum with an external environment, no external forces act on the system, which stays in a thermodynamic equilibrium.

Our key observation is that quantum fluctuations can provide a negative contribution to the moment of inertia because in quantum field theory, the regularized zero-point energy can locally take negative values. A negative moment of inertia renders the nonrotating state unstable against the spontaneous onset of rotation because an increase in the angular momentum decreases the appropriate free energy. The rotational runaway triggered by the quantum component is stabilized by the classical subsystem that, on the contrary, increases its energy with the angular momentum. The entire system develops energy minima at nonzero angular velocity, thus realizing a classical time-crystalline ground state, which was first proposed in Ref.~\cite{Shapere2012}.

The energy minima occur where the relation between angular velocity and angular momentum becomes multivalued and, thus, non-invertible. The Legendre transformation develops branches leading to a non-analyticity of the Hamiltonian description in terms of the canonical angular momentum. As a result, the usual argument that an unconstrained energy minimum must be stationary cannot be applied.

We demonstrated that our idealized ring-field model exhibits long-range temporal order, manifested by persistent oscillations of the two-point correlation function that survive in the thermodynamic limit. This semiclassical model evades the conclusions of the no-go theorems that forbid the existence of spontaneously rotating quantum time crystals~\cite{Bruno2013, Nozires2013, Watanabe2015}. 

\begin{acknowledgments}
The authors thank Thors Hans Hansson for useful comments. FW is supported by the U.S. Department of Energy under grant Contract Number DE-SC0012567 and by the Swedish Research Council under Contract No. 335-2014-7424. During the initial stages of this work, MC has been partially supported by the EU’s NextGenerationEU instrument through the National Recovery and Resilience Plan of Romania - Pillar III-C9-I8, managed by the Ministry of Research, Innovation and Digitization, within the project FORQ, contract no.~760079/23.05.2023 code CF 103/15.11.2022. 
\end{acknowledgments}

\appendix

\section{Scalar field on a rotating ring}
\label{app_energy_momentum_tensor}

In this appendix, we summarize basic properties of the scalar fields on a rotating ring with a Dirichlet cut. First, we discuss the quantization of the scalar field theory in the corotating reference frame. Then, we calculate the Wightman function using the point-splitting regularization method and determine the renormalized energy-momentum tensor in both corotating and laboratory reference frames.

\subsubsection{Quantization in the corotating reference frame}

The Lagrangian in the corotating reference frame~\eqref{eq_L_Omega} describes a relativistic field theory in a curvilinear space with the line element 
\begin{align}
    d s^2 = d t^2 - \Omega_R^{-2} (d\vartheta + \Omega d t)^2\,,
    \label{eq_line_element}
\end{align}
that specifies the metric
\begin{align}
 g_{\mu\nu} = 
 \begin{pmatrix} 1 - (\Omega/\Omega_R)^2 &-\Omega/\Omega_R^2 \\
 -\Omega/\Omega_R^2 & -1/\Omega_R^2
 \end{pmatrix}\,,
 \label{eq_gmunu}
\end{align}
with the inverse
\begin{align}
  g^{\mu\nu} = 
 \begin{pmatrix}
 1 & -\Omega\\
 -\Omega & \Omega^2 - \Omega_R^2
 \end{pmatrix}\,.
 \label{eq_gmunu_inverse}
\end{align}
We introduced the maximal allowed angular frequency,
\begin{align}
	\Omega_R = \frac{c_\phi}{R}\,,
    \label{eq_Omega_R}
\end{align}
corresponding to the null geodesics, $d s^2 = 0$, associated with the line element~\eqref{eq_line_element} at a fixed corotating angle $\vartheta$.

In a classical field theory, the canonical momentum in the corotating reference frame is as follows:
\begin{align}
	\Pi = \frac{\partial {\mathcal L}_{\rm rot}}{\partial (\partial_t \phi)} 
    = \partial_t \phi - \Omega \partial_\vartheta \phi\,.
\end{align}
The Hamiltonian density is, consequently,
\begin{align}
{\mathcal H}_{\rm rot} = & \, \Pi\, \partial_t \phi - {\mathcal L}_{\rm rot} \nonumber\\
 = &\, 
 \underbrace{\, \frac{1}{2} \Pi^2 + \frac{c_\phi^2}{2R^2} (\partial_\vartheta\phi)^2\,}_{{\mathcal H}_{\rm lab}}
 +
 \underbrace{\,\frac{}{} \Omega \Pi\,\partial_\vartheta \phi\,}_{- \Omega {\mathcal J}}\nonumber\\
 = &\, {\mathcal H}_{\rm lab} - \Omega {\mathcal J} \,.
 \label{eq_H_rot}
\end{align}

In the co-rotating reference frame, the canonically quantized field ${\hat \phi}$ has the form:
\begin{align}
 {\hat \phi}(t,\vartheta) = \sqrt{\hbar}\sum_{m = 1}^{\infty} \Bigl(u_m(t,\vartheta) {\hat a}_m 
 + u_m^*(t,\vartheta) {\hat a}_m^\dagger \Bigr)\,,
\label{eq_hat_phi}
\end{align}
where the normal modes $u_m$ are given in Eq.~\eqref{eq_standing_wave}. The operators ${\hat a}^\dagger_m$ and ${\hat a}_m$ are the creation and annihilation operators, respectively, for field quanta in mode $m$. These operators satisfy the canonical commutation relation: $[{\hat a}_m, {\hat a}_n^\dagger] = \delta_{mn}$. The vacuum is defined by ${\hat a} |0 \rangle = 0$, which also implies $\langle 0| {\hat a}^\dagger = 0$.

With symmetric operator ordering, the Hamiltonian density operator~\eqref{eq_H_rot} gives us the Hamiltonian:
\begin{align}
\hat{H}_{\rm rot} = \frac{R}{2}\int_0^{2\pi}d\vartheta\, \Bigl[ \hat{\Pi}^{\,2}
+ \frac{c_\phi^2}{R^2} (\partial_\vartheta\hat{\phi})^2 + \Omega\left\{ \hat{\Pi},\partial_\vartheta\hat{\phi} \right\} \Bigr]\,,
\label{eq_H_rot_int}
\end{align}
where $\{{\hat A}, {\hat B}\} = {\hat A}{\hat B} + {\hat B} {\hat A}$.

One can verify that the canonical momentum density,
\begin{align}
	{\hat \Pi}(t,\vartheta) = D_t {\hat \phi}(t,\vartheta)\,,
\end{align}
is conjugate to the field operator~\eqref{eq_hat_phi}:
\begin{align}
	 [\hat\phi(t,\vartheta), \hat\Pi(t,\vartheta')] = \frac{i\hbar}{R}\delta(\vartheta - \vartheta')\,.
\end{align}
These relations ensure the correct quantum evolution generated by the Hamiltonian~\eqref{eq_H_rot_int} in the corotating reference frame:
\begin{align}
	\partial_t {\hat \phi} = \frac{i}{\hbar} \bigl[{\hat H}_{\rm rot}, {\hat \phi}\bigr]\,,
\end{align}

Substituting the eigenmodes~\eqref{eq_standing_wave} into Eq.~\eqref{eq_H_rot_int} and performing the integration over the angle $\vartheta$, one gets the oscillator-type Hamiltonian:
\begin{align}
{\hat H}_{\rm rot} = \sum_{n=1}^{\infty}\hbar\omega_n \Bigl( \hat{a}_n^\dagger \hat{a}_n + \frac{1}{2} \Bigr)\,,
\label{eq_H_rot_osc}
\end{align}
where the corotating energies are given in Eq.~\eqref{eq_tilde_Omega}. After the subtraction of the vacuum contribution, the expectation value of the Hamiltonian~\eqref{eq_H_rot_osc} gives us the renormalized zero-point energy of quantum fields in the corotating reference frame, $\langle {\hat H}_{\rm rot} \rangle = E^{(\phi)}_{\rm rot}(\Omega)$, which coincides with the result in Eq.~\eqref{eq_E_zero_point}.\footnote{To simplify our notations, we use $\langle 0 | {\cal O} | 0 \rangle \equiv \langle {\cal O} \rangle$ for vacuum expectation values.}

\subsubsection{The Wightman two-point function}

In our system, the vacuum expectation value of the one-point function vanishes, $\langle {\hat \phi}(x) \rangle = 0$. A nontrivial correlation function of the fields in the corotating reference frame is given by the Wightman two-point function:
\begin{align}
    W_{\rm rot}(x,x') = \langle \hat{\phi}(x)\hat{\phi}(x') \rangle 
    = \hbar\sum_{n=1}^{\infty}u_n(x)u_n^*(x')\,,	
    \label{eq_Wightman_function}
\end{align}
where $x = (t,\vartheta)$ and $x' = (t',\vartheta')$ are the corotating-frame coordinates, and in the last relation we used Eq.~\eqref{eq_hat_phi}. The Wightman function~\eqref{eq_Wightman_function} can be evaluated using the temporal point-splitting regularization~\cite{Milton2001}.

Substituting the normal modes~\eqref{eq_standing_wave} to Eq.~\eqref{eq_Wightman_function} and splitting the time separation by $t-t' \to t-t'-i\epsilon$, with a finite $\epsilon>0$, one gets the convergent Wightman function:
\begin{align}
W^{(\epsilon)}_{\rm rot}(t,\vartheta;t',\vartheta') = \frac{\hbar}{\pi c_\phi} \sum_{m=1}^{\infty}\frac{q^m}{m} \sin\frac{m \vartheta}{2} \sin\frac{m \vartheta'}{2}\,,
\label{eq_Wightman_1}
\end{align}
where
\begin{align}
	q = e^{ - \Delta \omega \epsilon - i \Delta \omega (t-t') +i (\Omega/\Omega_R) (\vartheta -\vartheta')/2}\,.
    \label{eq_q}
\end{align}
Here, we introduced the frequency gap between the modes~\eqref{eq_tilde_Omega}
\begin{align}
	\Delta\omega = \frac{\Omega_R}{2} \Bigl(1 - \frac{\Omega^2}{\Omega_R^2} \Bigr) 
    \quad \ {\rm {with}} \quad
    1 - \frac{\Omega^2}{\Omega_R^2} > 0\,.
    \label{eq_Delta_omega}
\end{align}

Using the identity, 
\begin{align}
	\sum_{n = 1}^\infty \frac{\xi^n}{n} = - \ln(1-\xi)\,,
\end{align}
the sum~\eqref{eq_Wightman_1} can be evaluated explicitly:
\begin{align}
W^{(\epsilon)}_{\rm rot}(x,x') = \frac{\hbar}{4\pi c_\phi} \ln \frac{1 - 2 q \cos[(\vartheta+\vartheta')/2] + q^2 }{1-2q\cos[(\vartheta-\vartheta')/2]+q^2 }\,.
\label{eq_Whitman_reg}
\end{align}
Below, we will use this (unrenormalized) Wightman function to compute the energy-momentum tensor. 

It is also instructive to calculate the Wightman function in the limit of coinciding points, $x' \to x$, which gives the fluctuation of the scalar field, $W^{(\epsilon)}_{\rm rot}(x,x) = \langle {\hat \phi}^2(x)\rangle^{(\epsilon)}_{\rm rot}$. In this limit, the function~\eqref{eq_Whitman_reg} vanishes when the coinciding points belong to the cut, $\vartheta = \vartheta' = 0,2\pi$, and diverges logarithmically in the points located to the interior of the ring. Introducing a local logarithmic counterterm $C_{\mathrm{ct}}(\epsilon) = - \hbar \ln(\epsilon \Lambda c_\phi/4)/(2\pi c_\phi)$ to cancel the short-distance divergence at $x' \to x$, we renormalize the Wightman function as  $W^{(\epsilon)}_{\rm rot}(t, \vartheta) \to W^{({\rm ren})}_{\rm rot}(t, \vartheta) = W^{(\epsilon)}_{\rm rot}(t, \vartheta) - C_{\mathrm{ct}}(\epsilon)$, and obtain:
\begin{align}
	W^{({\rm ren})}_{\rm rot}(t, \vartheta) \equiv & \, \langle {\hat \phi}^2(t,\vartheta)\rangle^{({\rm ren})}_{{\rm rot}} 
    \nonumber \\
    = & \,\frac{\hbar}{4 \pi c_\phi}
    \ln \biggl(\frac{c_\phi^4 \Lambda^2 R^2}{(c_\phi^2 - \Omega^2 R^2)^2} \sin^2\frac{\vartheta}{2} \biggr)\,,
    \label{eq_phi2_rot}
\end{align}
where $\Lambda$ is a renormalization scale parameter that has a dimension of an inverse length. A change of the renormalization scale, $\Lambda \to \Lambda'$, leads to an additive shift of the correlation function~\eqref{eq_phi2_rot} by an inessential constant.

In the corotating reference frame, the expectation value of field fluctuations~\eqref{eq_phi2_rot} does not depend on time~$t$. However, in the laboratory frame, the transformation~\eqref{eq_vartheta} gives us a time-dependent expression:
\begin{align}
	W^{({\rm ren})}_{\rm lab}(t, \theta) \equiv & \, \langle {\hat \phi}^2(t, \theta)\rangle^{({\rm ren})}_{{\rm lab}} \nonumber\\
    = &\, \frac{\hbar}{4 \pi c_\phi}
    \ln \biggl(\frac{c_\phi^4 \Lambda^2 R^2}{(c_\phi^2 - \Omega^2 R^2)^2} 
                \sin^2\frac{\theta - \Omega t}{2}\biggr)\,.
    \label{eq_phi2_lab}
\end{align}

\subsubsection{Four-point function}

The correlation function~\eqref{eq_LRTO} of the operator~\eqref{eq_Psi_def} can be evaluated with the help of Wick's theorem:
\begin{align}
    \langle \phi^2(x) \phi^2(x') \rangle = \langle \psi^2(x) \rangle \langle \psi^2(x') \rangle 
    + 2 W^2(x,x')\,,
\end{align}
where 
\begin{align}
	W(x,x') = \langle \phi(x) \phi(x')\rangle\,,
\end{align}
is the Wightman function in the laboratory reference frame. One gets:
\begin{align}
	\frac{1}{V^2} \langle {\hat \Psi}(0) {\hat \Psi}(t)\rangle = \frac{\hbar^2}{16\pi^2 c_\phi^2} 
    \bigl[\cos(\Omega t) + C_W(t)\bigr]\,,
    \label{eq_app_two_point}
\end{align}
where the first term in the brackets can be derived with the help of the one-point expectation value~\eqref{eq_Psi_1_vev} of the operator ${\hat \Psi}(t)$, and the second term is determined by the integrated square of the Wightman function of the scalar operators ${\hat\phi}(t,x)$:
\begin{align}
	C_W(t) = \frac{8 c_\phi^2}{\hbar^2} \int\limits_0^{2\pi} d \theta \int\limits_0^{2\pi} d \theta' \cos\theta \cos\theta' \, W^2_{\rm lab}(0,\theta;t,\theta')\,.
    \label{eq_C_W}
\end{align}
The Wightman function is evaluated in the corotating reference system~\eqref{eq_Wightman_1} with the subsequent coordinate transformation~\eqref{eq_vartheta}:
\begin{align}
    W_{\rm lab}(t,\theta;t',\theta') = W_{\rm rot}(t,[\theta - \Omega t]_{2\pi};t',[\theta' - \Omega t']_{2\pi})\,.	
    \label{eq_Wrot_Wlab}
\end{align}
The correlation function~\eqref{eq_C_W} can be represented as an integral over the angular variables of the square of the Wightman function given explicitly in Eq.~\eqref{eq_Whitman_reg}. In the general case, this integral cannot be evaluated in a concise form. However, in the slow-rotation regime, $\Omega R \ll c_\phi$, one can derive a compact analytical expression that remains finite in the ultraviolet limit. This regime is realized in a time-crystalline state $\Omega = \Omega_{\rm tc}$ of a sufficiently massive ring, for which $\Omega_{\rm tc} \ll R/c_\phi$, Eq.~\eqref{eq_J_Omega_c_phi}.

To obtain the leading-order contribution to the two-point correlation function~\eqref{eq_LRTO} in the slow-rotation regime, we take the limit $\Omega R \to 0$ and remove the ultraviolet time-splitting regulator by setting $\epsilon \to 0$ in Eq.~\eqref{eq_q}. Then, we use the series representation for the Wightman function~\eqref{eq_Wightman_1} in Eq.~\eqref{eq_Wrot_Wlab}, change the integration to the corotating frame angle~\eqref{eq_vartheta} and represent the correlator~\eqref{eq_C_W} as follows:
\begin{align}
  C_W(t) = &\, \frac{8}{\pi^2} \int\nolimits_0^{2\pi} d \vartheta \int\nolimits_0^{2\pi} d \vartheta' \cos\vartheta 
  \cos(\vartheta' + \Omega t) \\ 
  & \times \sum_{m,n = 1}^\infty \frac{e^{i \frac{(m + n)c_\phi t}{2R}}}{m n} 
  \sin \frac{m \vartheta}{2} \sin \frac{m \vartheta'}{2}
  \sin \frac{n \vartheta}{2} \sin \frac{n \vartheta'}{2},
  \nonumber
\end{align}
where $O\bigl(\Omega R/c_\phi\bigr)$ corrections are omitted.

Expanding $\cos(\vartheta' + \Omega t) = \cos\vartheta' \cos \Omega t - \sin\vartheta' \sin \Omega t$ and
using the following relations, 
\begin{align}
& \int\limits_0^{2\pi} d \vartheta \cos \vartheta \sin {\frac{m \vartheta}{2}} \sin {\frac{n \vartheta}{2}} 
= \frac{\pi}{2} \bigl(\delta_{m+2,n} {+} \delta_{n+2,m} {-} \delta_{m,1} \delta_{n,1} \bigr),
 \nonumber \\
&\int\limits_0^{2\pi} d \vartheta \cos \vartheta \sin \frac{(n+2)\vartheta}{2} \sin \frac{n \vartheta}{2} 
= \frac{\pi}{2}, \\
&\int\limits_0^{2\pi} d \vartheta \sin \vartheta \sin \frac{(n+2)\vartheta}{2} \sin \frac{n \vartheta}{2} 
= \int\limits_0^{2\pi} d \vartheta \sin \vartheta \sin^2 \frac{\vartheta}{2} =0 , \nonumber
\end{align}
valid for positive integers $m,n = 1,2, \dots$, one gets:
\begin{align}
	C_W(t) = \cos(\Omega t) g_W\bigl( e^{i c_\phi t/R} \bigr)\,,
\end{align}
where
\begin{align}
   g_W(z) = &\, 2 \left[2 \sum_{n=1}^\infty \frac{z^n}{n(n+2)} + 1 \right] z \nonumber\\
          = &\, 2 + 3 z - 2 (z - z^{-1}) \ln (1 - z)\,.
\end{align}
The last result leads us to Eqs.~\eqref{eq_two_point} and \eqref{eq_f_z} that describe the correlation function~\eqref{eq_app_two_point} for the modes that propagate with the speed of light, $c_\phi = c$, calculated in the slow-rotating limit, $\Omega R \ll c$.

\subsubsection{Renormalizing the energy-momentum tensor}

The canonical energy-momentum tensor in the co-rotating reference frame is:
\begin{align}
	 {(T^\mu_{\ \nu})}_{\rm rot} = &\, \frac{\partial{\mathcal L}_{\rm rot}} {\partial(\partial_\mu \phi)} \partial_\nu \phi 
               -\delta^\mu_{\, \nu} {\mathcal L}_{\rm rot} 
\label{eq_EMT_Noether} \\
               = &\, \partial^\mu \phi \, \partial_\nu \phi
               - \frac{1}{2} \delta^\mu_{\, \nu} 
               \bigl[(D_t \phi)^2 - \Omega_R^2 (\partial_\vartheta \phi)^2\bigr]\,.
\nonumber
\end{align}
The lowering and raising of Lorentz indices is performed with the metric~\eqref{eq_gmunu} and its inverse~\eqref{eq_gmunu_inverse}. 

The vacuum expectation value of the energy-momentum tensor~\eqref{eq_EMT_Noether} can be evaluated via the Wightman function~\eqref{eq_Wightman_function} by applying temporal point-splitting regularization. The symmetrized derivative correlator,
\begin{align}
C_{\alpha\beta}^{(\epsilon)}(x,x') &\, = \frac{1}{2}\langle 0|\{ \partial_\alpha \hat{\phi}(x), 
\partial_\beta \hat{\phi}(x')\}|0\rangle \nonumber\\
&\, = {\rm {Re}}\, \left[\partial_\alpha\partial_{\beta'}W^{(\epsilon)}_{\rm rot}(x,x')\right]\,,
\end{align}
allows us to express the regularized expectation value of the energy-momentum tensor~\eqref{eq_EMT_Noether} as follows:
\begin{align}
\langle T^\mu_{\ \nu}\rangle^{(\epsilon)}_{\rm rot}(x) = \lim_{x' \to x} \Bigl[ g^{\mu\alpha} C_{\alpha\nu}^{(\epsilon)}(x,x') - \frac{1}{2}\delta^\mu_{\, \nu} g^{\alpha\beta} C_{\alpha\beta}^{(\epsilon)}(x,x') \Bigr]\,.
\end{align}
The explicit calculation shows that the position-de\-pen\-dent contributions cancel in the limit $t' \to t$ and $\vartheta' \to \vartheta$, and we get a coordinate-independent quantity:
\begin{align}
	\langle T^\mu_{\ \nu}\rangle^{(\epsilon)}_{\rm rot} = & \, \frac{\hbar c_\phi}{8\pi R^2} \frac{1}{4\sinh^2(\Delta \omega\, \epsilon/2)} \nonumber\\
& \, \times 
\begin{pmatrix}
1 - \frac{\Omega^2}{\Omega_R^2} & -2 \frac{\Omega}{\Omega_R^2}\\
0 & - \Bigl(1 - \frac{\Omega^2}{\Omega_R^2}\Bigr)
\end{pmatrix}
\label{eq_Tmunu_reg}
\end{align}

The short-distance expansion gives the prefactor:
\begin{align}
\frac{1}{4\sinh^2(\Delta \omega\, \epsilon/2)} = \frac{1}{(\Delta \omega)^2\epsilon^2} - \frac{1}{12} + O(\epsilon^2)\,,
\label{eq_divergence}
\end{align}
which contains, in the limit $\epsilon \to 0$, the ultraviolet divergence term $O(\epsilon^{-2})$ and the finite contribution $O(1)$. In the limit of a large ring, $R \to \infty$, rotating with a fixed linear velocity, $\Omega R \equiv (\Omega/\Omega_R) c_\phi = {\rm{const}}$, the gap in frequencies between the nearest energy states~\eqref{eq_Delta_omega} vanishes and the eigenfrequency spectrum becomes continuous. The divergent term in Eq.~\eqref{eq_divergence} coincides with the integral over the continuum spectrum of the infinitesimally spaced frequency modes:
\begin{align}
\int_0^\infty d m \, m e^{- m \Delta \omega \epsilon} = \frac{1}{(\Delta \omega)^2\epsilon^2}\,.
\end{align}
Thus, the regularized energy-momentum tensor of the ring in the thermodynamic limit, $R \to \infty$, gets the form: 
\begin{align}
	\langle T^\mu_{\ \nu}\rangle^{(\epsilon)}_{\infty} = \frac{\hbar}{2\pi c_\phi\epsilon^2}  
    {\biggl(1 - \dfrac{\Omega^2}{\Omega_R^2} \biggr)}^{-1} 
\begin{pmatrix}
1 & - \frac{2 \Omega}{\Omega_R^2 - \Omega^2}\\[1mm]
0 & - 1
\end{pmatrix}\,,
\label{eq_Tmunu_inf}
\end{align}
where we used Eq.~\eqref{eq_Omega_R}.

Subtracting this divergent continuum contribution~\eqref{eq_Tmunu_inf} from the regularized finite-$R$ expression~\eqref{eq_Tmunu_reg} and taking then the $\epsilon \to 0$ limit, one arrives at a finite, renormalized energy-momentum tensor of the zero-point fluctuations in the co-rotating frame:
\begin{align}
	\langle T^\mu_{\ \nu}\rangle_{\rm rot} = \lim_{\epsilon \to 0} 
    \Bigl[\langle T^\mu_{\ \nu}\rangle^{(\epsilon)}_{\rm rot} - \langle T^\mu_{\ \nu}\rangle^{(\epsilon)}_{\infty}\Bigr]\,,
\end{align}
where the divergent $O(\epsilon^{-2})$ term cancels out. One gets the renormalized expression of the energy-momentum tensor in the corotating reference frame:
\begin{align}
	\langle T^\mu_{\ \nu}\rangle_{\rm rot} = -\frac{\hbar \Omega_R}{96\pi R} 
\begin{pmatrix}
1 - \frac{\Omega^2}{\Omega_R^2} & -2 \frac{\Omega}{\Omega_R^2}\\
0 & - \Bigl(1 - \frac{\Omega^2}{\Omega_R^2}\Bigr)
\end{pmatrix}.
\label{eq_Tmunu_rot}
\end{align}
This expression is valid at any point of the ring apart from the infinitely thin Dirichlet cut. All components of the energy-momentum tensor~\eqref{eq_Tmunu_rot} have no dependence on the angular coordinate $\vartheta$ and the time coordinate $t$.

\subsubsection{The energy-momentum tensor in the corotating frame}

The components of the energy-momentum tensor in the corotating reference frame~\eqref{eq_Tmunu_rot} have the following physical interpretation:
\begin{itemize}
    \item The upper diagonal component of \eqref{eq_Tmunu_rot} is the energy density in the co-rotating reference frame:
\begin{align}
	{\mathcal E}^{(\phi)}_{\rm rot} = \langle T^t_{\ t}\rangle_{\rm rot}
    = -\frac{\hbar \Omega_R}{96\pi R} \biggl(1 - \frac{\Omega^2}{\Omega_R^2}\biggr)\,.
\end{align}    
    The total renormalized energy of the zero-point fluctuations, $E^{(\phi)}_{\rm rot} = 2 \pi R \, {\mathcal E}^{(\phi)}_{\rm rot}$ coincides with our result~\eqref{eq_E_zero_point} that we obtained previously via a $\zeta$-regularized sum over the energy modes. 

    \item The lower diagonal component of \eqref{eq_Tmunu_rot} is the minus pressure (the tangential stress) of the zero-point fluctuations, ${\mathcal P}^{(\phi)}_{\rm rot} = - \langle T^\vartheta_{\ \vartheta}\rangle_{\rm rot}$. One can readily conclude that the energy-mo\-men\-tum tensor is traceless, $\langle T^\mu_{\ \mu}\rangle_{\rm rot} \equiv {\mathcal E}^{(\phi)}_{\rm rot} - {\mathcal P}^{(\phi)}_{\rm rot} = 0$, as expected for a free massless scalar field on the flat two-dimensional background~\eqref{eq_line_element}.

    \item The upper off-diagonal component of \eqref{eq_Tmunu_rot} is the minus physical angular-momentum density, 
\begin{align}
    {\mathcal J} = - \langle T^t_{\ \vartheta}\rangle_{\rm rot} = - \frac{\hbar \Omega}{48 \pi c_\phi}\,.	
    \label{eq_J_tc_Omega}
\end{align}
    The total angular momentum, $J = 2 \pi R \, {\mathcal J}$, recovers our previous result~\eqref{eq_J_phi} obtained from the thermodynamic considerations. 

    \item The lower off-diagonal component of \eqref{eq_Tmunu_rot} represents the angular energy flux. In the corotating reference frame, quantum fluctuations are the standing waves~\eqref{eq_standing_wave} that bring an equal amount of energy flux in opposite directions. Consequently, the total flux of energy in the corotating reference frame vanishes, ${\mathcal S}_{\rm rot} = \langle T_{\ \, t}^\vartheta\rangle_{\rm rot} = 0$.
    
\end{itemize}

\subsubsection{The energy-momentum tensor in the laboratory frame}

The energy-momentum tensor in the laboratory reference frame $x^\mu_{\rm lab} = (t, \theta)$ is related to the tensor in the corotating reference frame $x^\mu_{\rm rot} = (t, \vartheta = {[\theta - \Omega t]}_{2 \pi})$, via the transformation
\begin{align}
{(T^\mu_{\ \nu})}_{\rm lab} = A^\mu{}_\alpha\, {(T^\alpha_{\ \beta})}_{\rm rot}\, (A^{-1})^\beta{}_\nu\,,
\end{align}
where, 
\begin{align}
A^\mu_{\ \alpha} = &\, \frac{\partial x^\mu_{\rm lab}}{\partial x^\alpha_{\rm rot}} =
\begin{pmatrix}
1 & 0\\
\Omega & 1
\end{pmatrix}, \\
(A^{-1})^\beta_{\ \nu} = &\, \frac{\partial x^\beta_{\rm rot}}{\partial x^\nu_{\rm lab}} =
\begin{pmatrix}
1 & 0\\
-\Omega & 1
\end{pmatrix},
\end{align}
are the Jacobian matrices. One gets:
\begin{align}
\left\langle T^\mu_{\ \nu} \right\rangle_{\rm lab} = &\,
- \frac{\hbar \Omega_R}{96\pi R}
\begin{pmatrix}
1 + \frac{\Omega^2}{\Omega_R^2} & -\frac{2\Omega}{\Omega_R^2}\\[5pt]
2\Omega & - \Bigl(1 + \frac{\Omega^2}{\Omega_R^2}\Bigr)
\end{pmatrix}
\nonumber \\
\equiv & \, - \frac{\hbar \Omega_R}{96\pi R}
\begin{pmatrix}
1 + \frac{{\mathcal J}^2}{{\mathcal J}_R^2} & -\frac{2}{\Omega_R} \frac{{\mathcal J}}{{\mathcal J}_R }\\[5pt]
2 \Omega_R \frac{{\mathcal J}}{{\mathcal J}_R} & - \Bigl(1 + \frac{{\mathcal J}^2}{{\mathcal J}_R^2} \Bigr)
\end{pmatrix}.
\label{eq_Tmunu_lab}
\end{align}
The second line of Eq.~\eqref{eq_Tmunu_lab} is expressed in terms of the angular momentum density~\eqref{eq_J_tc_Omega}, which is a suitable thermodynamic control parameter in the laboratory reference frame. In Eq.~\eqref{eq_Tmunu_lab},
\begin{align}
	{\mathcal J}_R \equiv {\mathcal J}(\Omega_R) = - \frac{\hbar}{48 \pi R}\,,
\end{align}
is the angular momentum density~\eqref{eq_J_tc_Omega} generated by the ring rotating with the angular velocity in the limit $\Omega \to \Omega_R$, Eq.~\eqref{eq_Omega_R}.

The components of the energy-momentum tensor in the laboratory reference frame~\eqref{eq_Tmunu_lab} are as follows:
\begin{itemize}
    \item The upper diagonal component of \eqref{eq_Tmunu_lab} is the energy density of the zero-point fluctuations in the laboratory reference frame:
\begin{align}
	{\mathcal E}^{(\phi)}_{\rm lab} = \langle T^t_{\ t}\rangle_{\rm lab}
    = -\frac{\hbar \Omega_R}{96\pi R} \biggl(1 + \frac{{\mathcal J}^2}{{\mathcal J}_R^2}\biggr)\,.
\end{align}    
    The total energy calculated in the laboratory frame, $E^{(\phi)}_{\rm lab} = 2 \pi R\, {\mathcal E}^{(\phi)}_{\rm lab}$, coincides with our previous result~\eqref{eq_F_lab_zero_point}. 
    
    \item The lower diagonal component of \eqref{eq_Tmunu_lab} is the pressure of zero-point fluctuations determined in the laboratory frame, ${\mathcal P}^{(\phi)}_{\rm lab} = - \langle T^\theta_{\ \theta}\rangle_{\rm lab} = {\mathcal E}^{(\phi)}_{\rm lab}$. The energy-momentum tensor in the laboratory reference frame remains traceless, $\left\langle T^\mu_{\ \mu} \right\rangle_{\rm lab} = 0$, in consistency with the conformal invariance.
    
    \item The upper off-diagonal component of \eqref{eq_Tmunu_lab} is the minus angular-momentum density of the fluctuations, ${\mathcal J} = - \langle T^t_{\ \theta}\rangle_{\rm lab}$, which coincides with our previous expression~\eqref{eq_J_tc_Omega}. 
    
    \item The lower off-diagonal component of \eqref{eq_Tmunu_lab} is the energy current density specified in the laboratory reference frame, ${\mathcal S}_{\rm lab} = \langle T^\theta_{\ \, t}\rangle_{\rm lab}$. 

\end{itemize}

The physical energy flux density, defined with respect to the physical length of the ring $d l = R d \theta$, is $j_E = R {\mathcal S}_{\rm lab}$. The physical tangential momentum density is, correspondingly, $g = {\mathcal J}/R$, with ${\mathcal J} = - \langle T^t_{\ \theta}\rangle_{\rm lab}$. The proportionality of the off-diagonal elements of the energy-momentum tensor in the laboratory frame~\eqref{eq_Tmunu_lab}, 
\begin{align}
    \langle T^\theta_{\ \, t}\rangle_{\rm lab} = - \Omega_R^2 \langle T^t_{\ \theta}\rangle_{\rm lab} \equiv - (c_\phi/R)^2 \langle T^t_{\ \theta}\rangle_{\rm lab}\,,	
\end{align}
recovers the known relation between the energy flux, $j_E$, and the momentum density, $g$: $j_E = c_\phi^2 g$~\cite{Feynman2011}.

\bibliography{references}

@book{LL5,
  title     = "Statistical Physics. Part I",
  author    = "Landau, L. D. and Lifshitz, E. M.",
  publisher = "Butterworth-Heinemann",
  volume    = 5,
  edition   =  3,
  month     =  aug,
  year      =  1996,
  address   = "Oxford, England"
}

@book{LL9,
  title     = "Statistical Physics. Part II",
  author    = "Landau, L. D. and Lifshitz, E. M.",
  publisher = "Butterworth-Heinemann",
  volume    = 9,
  edition   =  3,
  month     =  aug,
  year      =  1996,
  address   = "Oxford, England"
}

@article{Yang2021,
  title = {An ultrawide-zero-frequency bandgap metamaterial with negative moment of inertia and stiffness},
  volume = {23},
  ISSN = {1367-2630},
  url = {http://dx.doi.org/10.1088/1367-2630/abef28},
  DOI = {10.1088/1367-2630/abef28},
  number = {4},
  journal = {New Journal of Physics},
  publisher = {IOP Publishing},
  author = {Yang,  Leiyu and Wang,  Lifeng},
  year = {2021},
  month = apr,
  pages = {043003}
}

@article{Braguta:2023yjn,
    author = "Braguta, Victor V. and Chernodub, Maxim N. and Roenko, Artem A. and Sychev, Dmitrii A.",
    title = "{Negative moment of inertia and rotational instability of gluon plasma}",
    doi = "10.1016/j.physletb.2024.138604",
    journal = "Phys. Lett. B",
    volume = "852",
    pages = "138604",
    year = "2024"
}

@article{Braguta:2023tqz,
    author = "Braguta, Victor V. and Chernodub, Maxim N. and Kudrov, Ilya E. and Roenko, Artem A. and Sychev, Dmitrii A.",
    title = "{Negative Barnett effect, negative moment of inertia of the gluon plasma, and thermal evaporation of the chromomagnetic condensate}",
    doi = "10.1103/PhysRevD.110.014511",
    journal = "Phys. Rev. D",
    volume = "110",
    number = "1",
    pages = "014511",
    year = "2024"
}

@article{Liu2023,
    author = {Liu, Shuanglong and Chen, Fei and Yang, Tian and Parker, Robert G. and Wang, Pai and Yang, Tianzhi},
    title = {Experimental observation of negative rotational inertia},
    journal = {Applied Physics Letters},
    volume = {123},
    number = {12},
    pages = {121701},
    year = {2023},
    month = {09},
    issn = {0003-6951},
    doi = {10.1063/5.0155865},
    url = {https://doi.org/10.1063/5.0155865}
}

@article{Loncar2022,
  title = {Negative-Inertia Converters: Devices Manifesting Negative Mass and Negative Moment of Inertia},
  volume = {14},
  ISSN = {2073-8994},
  url = {http://dx.doi.org/10.3390/sym14030529},
  DOI = {10.3390/sym14030529},
  number = {3},
  journal = {Symmetry},
  publisher = {MDPI AG},
  author = {Lončar,  Josip and Igrec,  Bojan and Babić,  Dubravko},
  year = {2022},
  month = mar,
  pages = {529}
}

@article{Chernodub:2012ry,
    author = "Chernodub, M. N.",
    title = "{Permanently rotating devices: extracting rotation from quantum vacuum fluctuations?}",
    eprint = "1203.6588",
    archivePrefix = "arXiv",
    primaryClass = "quant-ph",
    month = "3",
    year = "2012"
}

@article{Chernodub:2012em,
    author = "Chernodub, M. N.",
    title = "{Rotating Casimir systems: magnetic-field-enhanced perpetual motion, possible realization in doped nanotubes, and laws of thermodynamics}",
    doi = "10.1103/PhysRevD.87.025021",
    journal = "Phys. Rev. D",
    volume = "87",
    number = "2",
    pages = "025021",
    year = "2013"
}

@article{Flachi:2022hfj,
    author = "Flachi, Antonino and Edmonds, Matthew",
    title = "{Quantum vacuum, rotation, and nonlinear fields}",
    doi = "10.1103/PhysRevD.107.025008",
    journal = "Phys. Rev. D",
    volume = "107",
    number = "2",
    pages = "025008",
    year = "2023"
}

@article{Ambrus:2023bid,
    author = "Ambru\c{s}, Victor E. and Chernodub, Maxim N.",
    title = "{Rigidly rotating scalar fields: Between real divergence and imaginary fractalization}",
    doi = "10.1103/PhysRevD.108.085016",
    journal = "Phys. Rev. D",
    volume = "108",
    number = "8",
    pages = "085016",
    year = "2023"
}

@article{Wilczek2012,
  title = {Quantum Time Crystals},
  author = {Wilczek, Frank},
  journal = {Phys. Rev. Lett.},
  volume = {109},
  issue = {16},
  pages = {160401},
  numpages = {5},
  year = {2012},
  month = {Oct},
  publisher = {American Physical Society},
  doi = {10.1103/PhysRevLett.109.160401},
  url = {https://link.aps.org/doi/10.1103/PhysRevLett.109.160401}
}

@article{Shapere2012,
  title = {Classical Time Crystals},
  author = {Shapere, Alfred and Wilczek, Frank},
  journal = {Phys. Rev. Lett.},
  volume = {109},
  issue = {16},
  pages = {160402},
  numpages = {4},
  year = {2012},
  month = {Oct},
  publisher = {American Physical Society},
  doi = {10.1103/PhysRevLett.109.160402},
  url = {https://link.aps.org/doi/10.1103/PhysRevLett.109.160402}
}

@article{Shapere2012Branched,
  title = {Branched Quantization},
  author = {Shapere, Alfred and Wilczek, Frank},
  journal = {Phys. Rev. Lett.},
  volume = {109},
  issue = {20},
  pages = {200402},
  numpages = {5},
  year = {2012},
  month = {Nov},
  publisher = {American Physical Society},
  doi = {10.1103/PhysRevLett.109.200402},
  url = {https://link.aps.org/doi/10.1103/PhysRevLett.109.200402}
}

@article{Nozires2013,
doi = {10.1209/0295-5075/103/57008},
url = {https://doi.org/10.1209/0295-5075/103/57008},
year = {2013},
month = {sep},
publisher = {EDP Sciences, IOP Publishing and Società Italiana di Fisica},
volume = {103},
number = {5},
pages = {57008},
author = {Nozières, Philippe},
title = {Time crystals: Can diamagnetic currents drive a charge density wave into rotation?},
journal = {Europhysics Letters}
}

@article{Bruno2013,
  title = {Impossibility of Spontaneously Rotating Time Crystals: A No-Go Theorem},
  author = {Bruno, Patrick},
  journal = {Phys. Rev. Lett.},
  volume = {111},
  issue = {7},
  pages = {070402},
  numpages = {5},
  year = {2013},
  month = {Aug},
  publisher = {American Physical Society},
  doi = {10.1103/PhysRevLett.111.070402},
  url = {https://link.aps.org/doi/10.1103/PhysRevLett.111.070402}
}

@article{Watanabe2015,
  title = {Absence of Quantum Time Crystals},
  author = {Watanabe, Haruki and Oshikawa, Masaki},
  journal = {Phys. Rev. Lett.},
  volume = {114},
  issue = {25},
  pages = {251603},
  numpages = {5},
  year = {2015},
  month = {Jun},
  publisher = {American Physical Society},
  doi = {10.1103/PhysRevLett.114.251603},
  url = {https://link.aps.org/doi/10.1103/PhysRevLett.114.251603}
}

@article{Else2020,
  title = {Discrete Time Crystals},
  volume = {11},
  ISSN = {1947-5462},
  url = {http://dx.doi.org/10.1146/annurev-conmatphys-031119-050658},
  DOI = {10.1146/annurev-conmatphys-031119-050658},
  number = {1},
  journal = {Annual Review of Condensed Matter Physics},
  publisher = {Annual Reviews},
  author = {Else,  Dominic V. and Monroe,  Christopher and Nayak,  Chetan and Yao,  Norman Y.},
  year = {2020},
  month = Mar,
  pages = {467–499}
}

@article{Zhang2017,
  title = {Observation of a discrete time crystal},
  volume = {543},
  ISSN = {1476},
  url = {http://dx.doi.org/10.1038/nature21413},
  DOI = {10.1038/nature21413},
  number = {7644},
  journal = {Nature},
  publisher = {Springer Science and Business Media LLC},
  author = {Zhang,  J. and Hess,  P. W. and Kyprianidis,  A. and Becker,  P. and Lee,  A. and Smith,  J. and Pagano,  G. and Potirniche,  I.-D. and Potter,  A. C. and Vishwanath,  A. and Yao,  N. Y. and Monroe,  C.},
  year = {2017},
  month = mar,
  pages = {217}
}

@article{Choi2017,
  title = {Observation of discrete time-crystalline order in a disordered dipolar many-body system},
  volume = {543},
  ISSN = {1476-4687},
  url = {http://dx.doi.org/10.1038/nature21426},
  DOI = {10.1038/nature21426},
  number = {7644},
  journal = {Nature},
  publisher = {Springer Science and Business Media LLC},
  author = {Choi,  Soonwon and Choi,  Joonhee and Landig,  Renate and Kucsko,  Georg and Zhou,  Hengyun and Isoya,  Junichi and Jelezko,  Fedor and Onoda,  Shinobu and Sumiya,  Hitoshi and Khemani,  Vedika and von Keyserlingk,  Curt and Yao,  Norman Y. and Demler,  Eugene and Lukin,  Mikhail D.},
  year = {2017},
  month = mar,
  pages = {221}
}

@article{Zaletel2023,
  title = {Colloquium: Quantum and classical discrete time crystals},
  author = {Zaletel, Michael P. and Lukin, Mikhail and Monroe, Christopher and Nayak, Chetan and Wilczek, Frank and Yao, Norman Y.},
  journal = {Rev. Mod. Phys.},
  volume = {95},
  issue = {3},
  pages = {031001},
  numpages = {34},
  year = {2023},
  month = {Jul},
  publisher = {American Physical Society},
  doi = {10.1103/RevModPhys.95.031001},
  url = {https://link.aps.org/doi/10.1103/RevModPhys.95.031001}
}

@article{Niemi2025,
  title = {No Massless {Goldstone} Bosons in {Hamiltonian} Time Crystals},
  author = {Niemi, Antti J.},
  journal = {Phys. Rev. Lett.},
  volume = {135},
  issue = {23},
  pages = {230201},
  numpages = {6},
  year = {2025},
  month = {Dec},
  publisher = {American Physical Society},
  doi = {10.1103/sytq-kjbr},
  url = {https://link.aps.org/doi/10.1103/sytq-kjbr}
}

@article{Maslov2004,
  title = {Zeroth-Order Phase Transitions},
  volume = {76},
  ISSN = {1573-8876},
  url = {http://dx.doi.org/10.1023/B:MATN.0000049669.32515.f0},
  DOI = {10.1023/b:matn.0000049669.32515.f0},
  number = {5–6},
  journal = {Mathematical Notes},
  publisher = {Springer Science and Business Media LLC},
  author = {Maslov,  V. P.},
  year = {2004},
  month = nov,
  pages = {697}
}

@article{Bar2018,
  title = {Kinetic Spinodal Instabilities in the {Mott} Transition in {${\mathrm{V}}_{2}{\mathrm{O}}_{3}$}: Evidence from Hysteresis Scaling and Dissipative Phase Ordering},
  author = {Bar, Tapas and Choudhary, Sujeet Kumar and Ashraf, Md. Arsalan and Sujith, K. S. and Puri, Sanjay and Raj, Satyabrata and Bansal, Bhavtosh},
  journal = {Phys. Rev. Lett.},
  volume = {121},
  issue = {4},
  pages = {045701},
  numpages = {7},
  year = {2018},
  month = {Jul},
  publisher = {American Physical Society},
  doi = {10.1103/PhysRevLett.121.045701},
  url = {https://link.aps.org/doi/10.1103/PhysRevLett.121.045701}
}

@article{Hou2021,
  title = {Zeroth-order phase transition in the {Blume-Emery-Griffiths} model without bilinear exchange coupling},
  author = {Hou, Ji-Xuan},
  journal = {Phys. Rev. E},
  volume = {104},
  issue = {2},
  pages = {024114},
  numpages = {5},
  year = {2021},
  month = {Aug},
  publisher = {American Physical Society},
  doi = {10.1103/PhysRevE.104.024114},
  url = {https://link.aps.org/doi/10.1103/PhysRevE.104.024114}
}

@book{Milton2001,
  title = {The Casimir Effect: Physical Manifestations of Zero-Point Energy},
  ISBN = {9789812810526},
  url = {http://dx.doi.org/10.1142/4505},
  DOI = {10.1142/4505},
  publisher = {World Scientific},
  author = {Milton,  K A},
  year = {2001},
  month = oct 
}

@article{Casimir:1948dh,
    author = "Casimir, H. B. G.",
    title = "{On the attraction between two perfectly conducting plates}",
    journal = "Indag. Math.",
    volume = "10",
    number = "4",
    pages = "261",
    year = "1948"
}

@article{Landau1941,
  title = {Theory of the Superfluidity of {Helium II}},
  volume = {60},
  ISSN = {0031-899X},
  url = {http://dx.doi.org/10.1103/PhysRev.60.356},
  DOI = {10.1103/physrev.60.356},
  number = {4},
  journal = {Physical Review},
  publisher = {American Physical Society (APS)},
  author = {Landau,  L.},
  year = {1941},
  month = aug,
  pages = {356–358}
}

@article{Bistritzer2011,
  title = {{Moiré} bands in twisted double-layer graphene},
  volume = {108},
  ISSN = {1091-6490},
  url = {http://dx.doi.org/10.1073/pnas.1108174108},
  DOI = {10.1073/pnas.1108174108},
  number = {30},
  journal = {Proceedings of the National Academy of Sciences},
  publisher = {Proceedings of the National Academy of Sciences},
  author = {Bistritzer,  Rafi and MacDonald,  Allan H.},
  year = {2011},
  month = jul,
  pages = {12233–12237}
}

@article{Oudich2024,
  title = {Engineered {Moiré} photonic and phononic superlattices},
  volume = {23},
  ISSN = {1476-4660},
  url = {http://dx.doi.org/10.1038/s41563-024-01950-9},
  DOI = {10.1038/s41563-024-01950-9},
  number = {9},
  journal = {Nature Materials},
  publisher = {Springer Science and Business Media LLC},
  author = {Oudich,  Mourad and Kong,  Xianghong and Zhang,  Tan and Qiu,  Chengwei and Jing,  Yun},
  year = {2024},
  month = aug,
  pages = {1169–1178}
}

@article{Becker2008,
  title = {Oscillations and interactions of dark and dark–bright solitons in {Bose–Einstein} condensates},
  volume = {4},
  ISSN = {1745-2481},
  url = {http://dx.doi.org/10.1038/nphys962},
  DOI = {10.1038/nphys962},
  number = {6},
  journal = {Nature Physics},
  publisher = {Springer Science and Business Media LLC},
  author = {Becker,  Christoph and Stellmer,  Simon and Soltan-Panahi,  Parvis and D\"{o}rscher,  S\"{o}ren and Baumert,  Mathis and Richter,  Eva-Maria and Kronj\"{a}ger,  Jochen and Bongs,  Kai and Sengstock,  Klaus},
  year = {2008},
  month = may,
  pages = {496–501}
}

@article{Zaremba1998,
  title = {Sound propagation in a cylindrical {Bose}-condensed gas},
  volume = {57},
  ISSN = {1094-1622},
  url = {http://dx.doi.org/10.1103/PhysRevA.57.518},
  DOI = {10.1103/physreva.57.518},
  number = {1},
  journal = {Physical Review A},
  publisher = {American Physical Society (APS)},
  author = {Zaremba,  E.},
  year = {1998},
  month = jan,
  pages = {518–521}
}

@article{Schaden:2012dp,
    author = "Schaden, Martin",
    title = "{Quantization and Renormalization and the Casimir Energy of a Scalar Field Interacting with a Rotating Ring}",
    eprint = "1211.2740",
    archivePrefix = "arXiv",
    primaryClass = "quant-ph",
    month = "11",
    year = "2012"
}

@article{Amico2022,
  title = {Colloquium: Atomtronic circuits: From many-body physics to quantum technologies},
  author = {Amico, Luigi and Anderson, Dana and Boshier, Malcolm and Brantut, Jean-Philippe and Kwek, Leong-Chuan and Minguzzi, Anna and von Klitzing, Wolf},
  journal = {Rev. Mod. Phys.},
  volume = {94},
  issue = {4},
  pages = {041001},
  numpages = {30},
  year = {2022},
  month = {Nov},
  publisher = {American Physical Society},
  doi = {10.1103/RevModPhys.94.041001},
  url = {https://link.aps.org/doi/10.1103/RevModPhys.94.041001}
}

@article{Gupta2005,
  title = {{Bose-Einstein} Condensation in a Circular Waveguide},
  author = {Gupta, S. and Murch, K. W. and Moore, K. L. and Purdy, T. P. and Stamper-Kurn, D. M.},
  journal = {Phys. Rev. Lett.},
  volume = {95},
  issue = {14},
  pages = {143201},
  numpages = {4},
  year = {2005},
  month = {Sep},
  publisher = {American Physical Society},
  doi = {10.1103/PhysRevLett.95.143201},
  url = {https://link.aps.org/doi/10.1103/PhysRevLett.95.143201}
}

@article{Ryu2007,
  title = {Observation of Persistent Flow of a {Bose-Einstein} Condensate in a Toroidal Trap},
  author = {Ryu, C. and Andersen, M. F. and Clad{\'e}, P. and Natarajan, Vasant and Helmerson, K. and Phillips, W. D.},
  journal = {Phys. Rev. Lett.},
  volume = {99},
  issue = {26},
  pages = {260401},
  numpages = {4},
  year = {2007},
  month = {Dec},
  publisher = {American Physical Society},
  doi = {10.1103/PhysRevLett.99.260401},
  url = {https://link.aps.org/doi/10.1103/PhysRevLett.99.260401}
}

@article{Palan2022,
  title = {Density correlations from analog {Hawking} radiation in the presence of atom losses},
  author = {Palan, Yash and W{\"u}ster, Sebastian},
  journal = {Phys. Rev. A},
  volume = {106},
  issue = {5},
  pages = {053317},
  numpages = {10},
  year = {2022},
  month = {Nov},
  publisher = {American Physical Society},
  doi = {10.1103/PhysRevA.106.053317},
  url = {https://link.aps.org/doi/10.1103/PhysRevA.106.053317}
}

@article{Alekseev2020,
  title = {Provenance of classical {Hamiltonian} time crystals},
  volume = {8},
  ISSN = {1029-8479},
  url = {http://dx.doi.org/10.1007/JHEP08(2020)035},
  pages = {35},
  journal = {Journal of High Energy Physics},
  publisher = {Springer Science and Business Media LLC},
  author = {Alekseev,  Anton and Dai,  Jin and Niemi,  Antti J.},
  year = {2020},
  month = aug 
}

@article{Garaud2021,
  title = {Vortex precession and exchange in a {Bose-Einstein} condensate},
  volume = {07},
  pages = {157},
  ISSN = {1029-8479},
  url = {http://dx.doi.org/10.1007/JHEP07(2021)157},
  DOI = {10.1007/jhep07(2021)157},
  number = {7},
  journal = {Journal of High Energy Physics},
  publisher = {Springer Science and Business Media LLC},
  author = {Garaud,  Julien and Dai,  Jin and Niemi,  Antti J.},
  year = {2021},
  month = jul 
}

@article{Dai2019,
  title = {Truncated dynamics, ring molecules, and mechanical time crystals},
  author = {Dai, Jin and Niemi, Antti J. and Peng, Xubiao and Wilczek, Frank},
  journal = {Phys. Rev. A},
  volume = {99},
  issue = {2},
  pages = {023425},
  numpages = {5},
  year = {2019},
  month = {Feb},
  publisher = {American Physical Society},
  doi = {10.1103/PhysRevA.99.023425},
  url = {https://link.aps.org/doi/10.1103/PhysRevA.99.023425}
}

@article{Iemini2018,
  title = {Boundary Time Crystals},
  author = {Iemini, F. and Russomanno, A. and Keeling, J. and Schir{\`o}, M. and Dalmonte, M. and Fazio, R.},
  journal = {Phys. Rev. Lett.},
  volume = {121},
  issue = {3},
  pages = {035301},
  numpages = {6},
  year = {2018},
  month = {Jul},
  publisher = {American Physical Society},
  doi = {10.1103/PhysRevLett.121.035301},
  url = {https://link.aps.org/doi/10.1103/PhysRevLett.121.035301}
}

@article{Bua2019,
    author = "Bu{\v{c}}a, Berislav and Tindall, Joseph and Jaksch, Dieter",
    title = "{Non-stationary coherent quantum many-body dynamics through dissipation}",
    doi = "10.1038/s41467-019-09757-y",
    journal = "Nature Commun.",
    volume = "10",
    number = "1",
    pages = "1730",
    year = "2019"
}

@article{Keler2019,
  title = {Emergent limit cycles and time crystal dynamics in an atom-cavity system},
  author = {Ke{\ss{}}ler, Hans and Cosme, Jayson G. and Hemmerling, Michal and Mathey, Ludwig and Hemmerich, Andreas},
  journal = {Phys. Rev. A},
  volume = {99},
  issue = {5},
  pages = {053605},
  numpages = {6},
  year = {2019},
  month = {May},
  publisher = {American Physical Society},
  doi = {10.1103/PhysRevA.99.053605},
  url = {https://link.aps.org/doi/10.1103/PhysRevA.99.053605}
}

@article{Kongkhambut2022,
  title = {Observation of a continuous time crystal},
  volume = {377},
  ISSN = {1095-9203},
  url = {http://dx.doi.org/10.1126/science.abo3382},
  DOI = {10.1126/science.abo3382},
  number = {6606},
  journal = {Science},
  publisher = {American Association for the Advancement of Science (AAAS)},
  author = {Kongkhambut,  Phatthamon and Skulte,  Jim and Mathey,  Ludwig and Cosme,  Jayson G. and Hemmerich,  Andreas and Keßler,  Hans},
  year = {2022},
  month = aug,
  pages = {670}
}

@article{Else2016,
  title = {Floquet Time Crystals},
  author = {Else, Dominic V. and Bauer, Bela and Nayak, Chetan},
  journal = {Phys. Rev. Lett.},
  volume = {117},
  issue = {9},
  pages = {090402},
  numpages = {5},
  year = {2016},
  month = {Aug},
  publisher = {American Physical Society},
  doi = {10.1103/PhysRevLett.117.090402},
  url = {https://link.aps.org/doi/10.1103/PhysRevLett.117.090402}
}

@book{Sacha2020,
  title = {Time Crystals},
  ISBN = {9783030525231},
  ISSN = {2197-6791},
  url = {http://dx.doi.org/10.1007/978-3-030-52523-1},
  DOI = {10.1007/978-3-030-52523-1},
  journal = {Springer Series on Atomic,  Optical,  and Plasma Physics},
  publisher = {Springer International Publishing},
  author = {Sacha,  Krzysztof},
  year = {2020}
}

@article{Yao2017,
    author = "Yao, Norman Y. and Potter, Andrew C. and Potirniche, Ionut-Dragos and Vishwanath, Ashvin",
    title = "{Discrete Time Crystals: Rigidity, Criticality, and Realizations}",
    doi = "10.1103/PhysRevLett.118.030401",
    journal = "Phys. Rev. Lett.",
    volume = "118",
    number = "3",
    pages = "030401",
    year = "2017"
}

@article{Favier2018,
  title = {Generalized analytic model for rotational and anisotropic metasolids},
  volume = {2},
  ISSN = {2399-6528},
  url = {http://dx.doi.org/10.1088/2399-6528/aab5a5},
  DOI = {10.1088/2399-6528/aab5a5},
  number = {3},
  journal = {Journal of Physics Communications},
  publisher = {IOP Publishing},
  author = {Favier,  Elie and Nemati,  Navid and Perrot,  Camille and He,  Qi-Chang},
  year = {2018},
  month = mar,
  pages = {035035}
}

@article{Hung2025,
  title = {Local resonance behavior of two-phase cylindrical composites},
  volume = {41},
  ISSN = {1811-8216},
  url = {http://dx.doi.org/10.1093/jom/ufaf038},
  DOI = {10.1093/jom/ufaf038},
  journal = {Journal of Mechanics},
  publisher = {Oxford University Press (OUP)},
  author = {Hung,  Yi-Chien and Chen,  Tungyang},
  year = {2025},
  pages = {494–509}
}

@book{Feynman2011,
  author = {Feynman, Richard P. and Leighton, Robert B. and Sands, Matthew},
  title = {{The Feynman Lectures on Physics}},
  volume = {2},
  edition = {{New Millennium}},
  publisher = {{Basic Books}},
  address = {New York},
  year = {2011},
  url = {https://www.feynmanlectures.caltech.edu/II_27.html}
}

@article{Carollo2022,
 title = {Exact solution of a boundary time-crystal phase transition: Time-translation symmetry breaking and non-{Markovian} dynamics of correlations},
  author = {Carollo, Federico and Lesanovsky, Igor},
  journal = {Phys. Rev. A},
  volume = {105},
  issue = {4},
  pages = {L040202},
  numpages = {6},
  year = {2022},
  month = {Apr},
  publisher = {American Physical Society},
  doi = {10.1103/PhysRevA.105.L040202},
  url = {https://link.aps.org/doi/10.1103/PhysRevA.105.L040202}
}

@book{Nishimori2010,
  title = {Elements of Phase Transitions and Critical Phenomena},
  isbn = {9780191722943},
  url = {http://dx.doi.org/10.1093/acprof:oso/9780199577224.001.0001},
  doi = {10.1093/acprof:oso/9780199577224.001.0001},
  publisher = {Oxford University Press},
  author = {Nishimori,  Hidetoshi and Ortiz,  Gerardo},
  year = {2010},
  month = Dec,
}

@article{Graham2004,
  title = {{The Dirichlet Casimir problem}},
  volume = {677},
  issn = {0550-3213},
  url = {http://dx.doi.org/10.1016/j.nuclphysb.2003.11.001},
  doi = {10.1016/j.nuclphysb.2003.11.001},
  number = {1-2},
  journal = {Nuclear Physics B},
  publisher = {Elsevier BV},
  author = {Graham,  N. and Jaffe,  R.L. and Khemani,  V. and Quandt,  M. and Schr\"{o}der,  O. and Weigel,  H.},
  year = {2004},
  month = Jan,
  pages = {379–404},
}

@article{Yang1952,
  title = {The Spontaneous Magnetization of a Two-Dimensional {Ising} Model},
  volume = {85},
  issn = {0031-899X},
  url = {http://dx.doi.org/10.1103/PhysRev.85.808},
  doi = {10.1103/physrev.85.808},
  number = {5},
  journal = {Physical Review},
  publisher = {American Physical Society (APS)},
  author = {Yang,  C. N.},
  year = {1952},
  month = Mar,
  pages = {808–816},
}

@article{Overton1955,
  title = {Temperature Variation of the Elastic Constants of Cubic Elements. {I. Copper}},
  volume = {98},
  ISSN = {0031-899X},
  url = {http://dx.doi.org/10.1103/PhysRev.98.969},
  DOI = {10.1103/physrev.98.969},
  number = {4},
  journal = {Physical Review},
  publisher = {American Physical Society (APS)},
  author = {Overton,  W. C. and Gaffney,  John},
  year = {1955},
  month = May,
  pages = {969–977}
}

@article{Forde2008,
  title = {Symmetrical {Taylor} impact studies of copper},
  volume = {465},
  ISSN = {1471-2946},
  url = {http://dx.doi.org/10.1098/rspa.2008.0205},
  DOI = {10.1098/rspa.2008.0205},
  number = {2103},
  journal = {Proceedings of the Royal Society A: Mathematical,  Physical and Engineering Sciences},
  publisher = {The Royal Society},
  author = {Forde,  L.C and Proud,  W.G and Walley,  S.M},
  year = {2008},
  month = Nov,
  pages = {769–790}
}

@book{AshcroftMermin1976,
  author    = {Ashcroft, Neil W. and Mermin, N. David},
  title     = {Solid State Physics},
  publisher = {Holt, Rinehart and Winston},
  address   = {New York},
  year      = {1976}
}

\end{document}